\documentclass[12pt,amsmath,amssymb,amsbsy,pre,nofootinbib,tightenlines,floatfix]{revtex4-2}
\usepackage{amsfonts} 
\usepackage{amsmath}
\usepackage{amssymb}
\usepackage{blindtext}
\usepackage{lineno}
\usepackage{cancel}
\usepackage{bm}
\usepackage{graphicx,nicefrac}
\usepackage{xfrac}
\usepackage[usenames, dvipsnames]{color} 
\usepackage{dcolumn}
\usepackage{epic} 
\usepackage{epsfig}
\usepackage{booktabs}
\usepackage{eucal} 
\usepackage{esdiff}
\usepackage{graphicx}
\usepackage[breaklinks,colorlinks = true,linkcolor = blue,urlcolor=blue,citecolor=red]{hyperref}

\newcommand{\taueta}{\tau_\eta}
\newcommand{\avg}[1]{\langle #1\rangle}

\begin{document}

\title{Kinematics, intermittency and irreversibility in the persistence of
Lagrangian energy fluctuations}
\author{Mrinal Jyoti Powdel}
\email{mrinal.jyoti@icts.res.in}
\affiliation{International Centre for Theoretical Sciences, Tata Institute of Fundamental Research, Bengaluru 560089, India}
\author{Samriddhi Sankar Ray}
\email{samriddhisankarray@gmail.com}
\affiliation{International Centre for Theoretical Sciences, Tata Institute of Fundamental Research, Bengaluru 560089, India}

\begin{abstract}
Fluid particles in turbulence gain kinetic energy gradually and lose it
abruptly, in so-called flights and crashes. We ask how long such events
last, and whether their timing carries an arrow of time, following $10^6$
tracers in a direct numerical simulation of homogeneous isotropic
turbulence at $Re_\lambda\approx220$. The descent of a crash to its point of
fastest energy loss is markedly shorter than its recovery, but this alone
is not a sign of irreversibility: a crash played backwards is a flight. The
proper test, comparing crashes with time-reversed flights, reveals a weak
but robust irreversibility in the timing of energy exchange: the tails of
the distributions of flight phases decay 2--9\% more slowly than those of
their time-reversed counterparts in crashes. To understand the persistence
statistics, we construct a sequence of time-reversible stochastic models of
the particle velocity, calibrated on statistics other than persistence. A Gaussian process with the measured velocity autocorrelation, which we call
the Gaussian surrogate, reproduces the asymmetry between descent and
recovery, which is therefore kinematic; owing to its smooth acceleration, it
also reproduces the typical durations of the events. The heavy persistence
tails, however, remain beyond its reach.
Long events occur where the local strain rate is weak, and running the
Gaussian process on a local clock set by the measured, nearly log-normal
fluctuations of the strain closes most of the gap, without fitted
parameters. 
What the clock misses is a persistent deceleration at the end of long crashes, which slows the particle more than in the model; this is also the phase in which the
irreversibility of the persistence statistics is largest.
\end{abstract}

\maketitle


\section{Introduction}
\label{sec:intro}

\begin{figure*}
    \centering
    \includegraphics[width=1.0\linewidth]{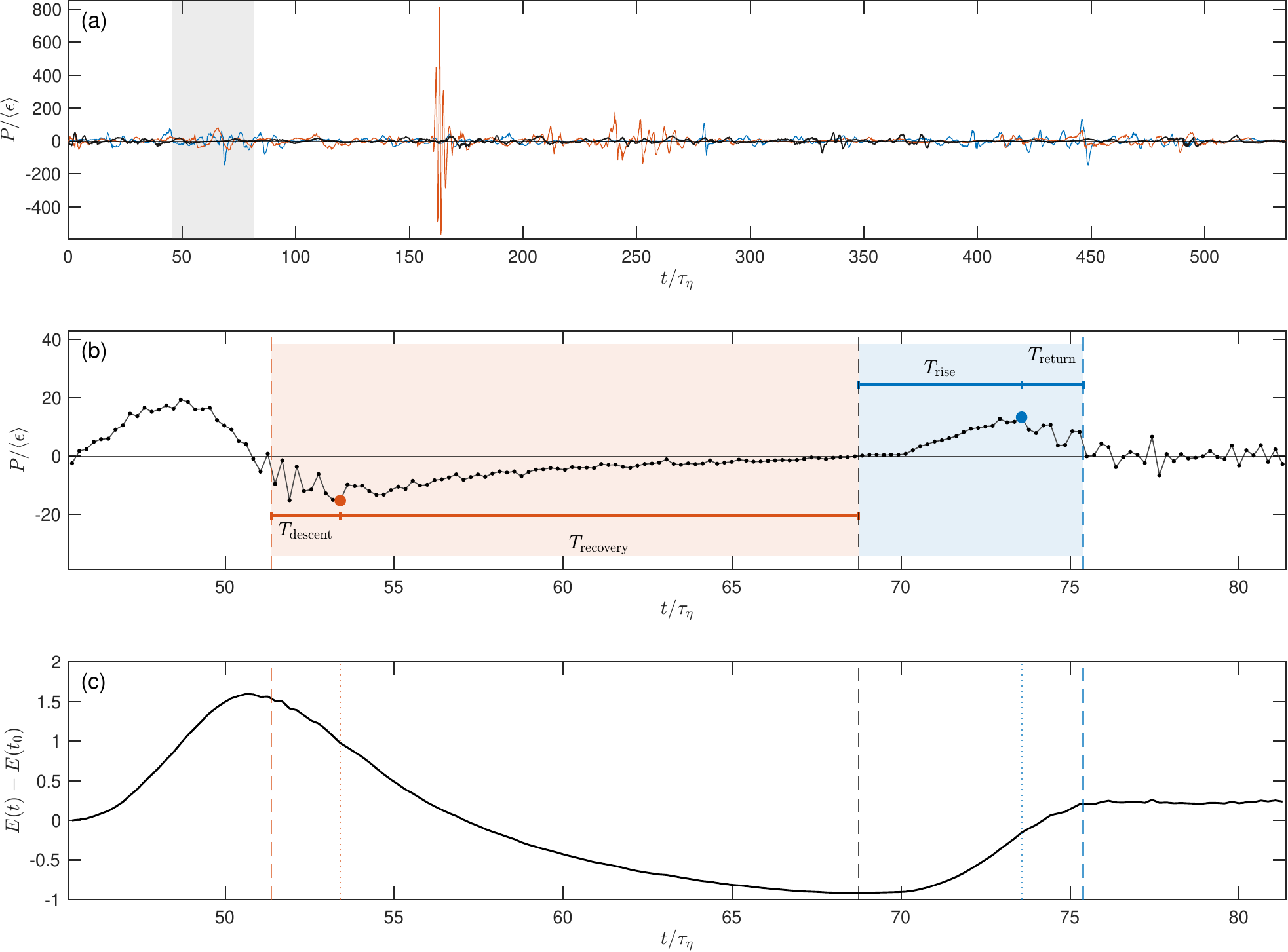}
    \caption{(a) Time evolution of the Lagrangian power $P$, normalised by
    the mean dissipation rate $\avg{\epsilon}$, along three fluid-particle
    trajectories over the full record; the signals exhibit intermittent
    fluctuations, with intense bursts interspersed by periods of relatively
    weak activity. Shaded: the window shown in (b) and (c). (b) A long crash
    followed by a flight. Zero crossings are placed midway between samples
    (dashed); the extremum of $P$ (filled circle) splits each event into
    descent and recovery (crash) or rise and return (flight). (c) The
    corresponding change of kinetic energy: a crash runs from a maximum to a
    minimum of $E$. Time is normalised by the Kolmogorov time scale,
    $\taueta$.}
    \label{fig:Pvst}
\end{figure*}

Turbulence is a paradigmatic example of a nonequilibrium dynamical system,
characterised by a continuous transfer of energy across a broad range of
spatial scales. In three-dimensional turbulence, energy injected at large
scales is transferred through the inertial range towards progressively smaller
scales, where it is ultimately dissipated by viscosity. This directed transfer
of energy, commonly referred to as the forward energy cascade, is a fundamental
manifestation of the time-irreversible nature of turbulent flows. At the level
of the governing equations, the inviscid Euler equations are invariant under
time reversal, whereas the viscous term in the Navier--Stokes equations breaks
this symmetry. Remarkably, the mean energy dissipation rate can remain finite
even in the limit of vanishing viscosity, a phenomenon known as the dissipative
anomaly~\cite{frisch1995turbulence}. Thus, irreversibility in turbulence is not
simply associated with the presence of finite viscosity, but is intimately
connected to the persistent transfer and dissipation of energy across scales.

While the energy cascade provides an Eulerian perspective on irreversibility,
its manifestations are equally evident in the dynamics of individual fluid
particles  and in the relative motion of groups of
particles~\cite{jucha2014time}. A Lagrangian description, in which fluid
particles are followed along their trajectories, offers a complementary
perspective, as it allows us to examine the temporal evolution of their kinetic
energy~\cite{yeung1989lagrangian,laporta2001fluid,mordant2001measurement,toschi2009lagrangian}.
An intriguing manifestation of time irreversibility in this description is the
occurrence of so-called flight--crash events, characterised by relatively
gradual gains in particle kinetic energy followed by rapid
losses~\cite{xu2014flight}. This asymmetry is reflected in the negatively
skewed probability distributions of Lagrangian kinetic energy increments: over
a given time lag, large energy losses are more probable than energy gains of
the same magnitude~\cite{xu2014flight,pumir2014redistribution,cencini2017time,Ray2018,picardo2020lagrangian,KVKiran2023irreversibility,powdel2026lagrangianirreversibilitystratifiedturbulence}.
For time lags small compared with the Kolmogorov time scale, these increments
are set by the instantaneous Lagrangian power,
$P(t)=\mathrm{D}E/\mathrm{D}t=\mathbf{u}\cdot\mathbf{a}$, where
$E=|\mathbf{u}|^2/2$, $\mathbf{u}$ is the fluid velocity and
$\mathbf{a}=\mathrm{D}\mathbf{u}/\mathrm{D}t$ is the material acceleration;
$P$ therefore offers a complementary characterisation of flight--crash
dynamics. Its statistics provide a direct probe of the time asymmetry of
particle energy fluctuations. Moreover, since the acceleration follows directly
from the Navier--Stokes equations, $P$ separates naturally into pressure-gradient
and viscous contributions, which makes it more amenable to analytical treatment
than finite-time energy increments.

While the time evolution of Lagrangian energy offers an intuitive picture of time
irreversibility, its signatures in the time evolution of Lagrangian power, on
the other hand, have received comparatively less attention. A typical time
series of $P$ exhibits an irregular sequence of fluctuations, with intense
bursts interspersed with periods of relatively weak activity, as illustrated in
Fig.~\ref{fig:Pvst}(a) for trajectories from our direct numerical simulations
(DNS). Such signals appear highly irregular along individual
trajectories; however, taken over a large number of particles, their
statistics may reveal an underlying temporal organisation. In particular, the
persistence of the sign of $P$, i.e., the duration of flights and crashes,
raises questions about their characteristic timescales and about a possible
asymmetry between the development and the relaxation of these events.
Persistence, the time for which a fluctuating quantity keeps its sign, is a
central notion in nonequilibrium statistical
physics~\cite{satya1996nontrivialexponent,bray2013persistence}, and persistence times have been used to
characterise the motion of particles in two- and three-dimensional
turbulence~\cite{perlekar2011persistence,bhatnagar2016long,bhatnagar2018heavyflightcrash,AKVbhatnagar2020first_passageCOVID,
BihariPadhan2025,persistenceactive2023amal}.
Understanding
these temporal features therefore provides a route towards examining
Lagrangian irreversibility beyond conventional measures based on moments and
correlation functions.

The asymmetry between the development and the relaxation of these events must,
however, be interpreted with care. A crash is naturally split, at its point of
fastest energy loss, into a descent and a recovery [Fig.~\ref{fig:Pvst}(b)], and
in our simulations the descent is markedly faster than the recovery, which, at
face value, suggests an arrow of time. Under time reversal, however, the power
transforms as $P(t)\to-P(-t)$: a crash played backwards is a \emph{flight}, its
recovery becoming the flight's rise and its descent the flight's return.
Time-reversal symmetry therefore relates crashes to flights, rather than the two
phases of a crash to each other; these phases differ already in kind, since a
crash begins at a maximum and ends at a minimum of $E$
[Fig.~\ref{fig:Pvst}(c)]. Thus, the proper test of irreversibility in the timing
of energy exchange compares each crash phase with its time-reversed counterpart
in flights.

Such a test establishes whether the timing of energy exchange is irreversible;
the origin of the persistence statistics, irreversible or not, is a separate
question. The coexistence of intense fluctuations and relatively quiescent
periods in Fig.~\ref{fig:Pvst} is reminiscent of signals generated by stochastic
processes with characteristic temporal correlations and intermittent
events~\cite{thomson1987criteria,pope1990velocity,sawford1991reynolds,pope2000turbulent,reynolds2003superstatistical}.
It is therefore natural to ask whether the essential statistical features of
Lagrangian power can be captured by relatively simple stochastic descriptions.
Rather than modelling the full complexity of turbulent dynamics, we seek minimal
stochastic models of the particle velocity that identify the essential
ingredients required to reproduce the observed persistence characteristics.
Some features of the persistence statistics may follow simply from how the
velocity of a particle decorrelates in time. Others may require the strong and
slowly varying fluctuations of the local small-scale activity that are
characteristic of turbulence. Others again may reflect a genuine difference
between the forward and the backward direction of time. Models built up step by
step, each adding one physical ingredient, can tell these possibilities apart,
provided they are calibrated on statistics other than those they are meant to
explain, and provided they are themselves time-reversible, so that any
crash--flight asymmetry in the simulations must reside in what the models leave
unexplained.

In this work, we follow this approach to investigate the temporal organisation
of Lagrangian flight--crash events using direct numerical simulations of
three-dimensional turbulence.
We find
that the timing of energy exchange does carry an arrow of time, albeit a weak
one: long phases of energy gain are slightly more probable than equally long
phases of energy loss played backwards. A sequence of time-reversible
stochastic models of the particle velocity then separates the kinematic part of
the persistence statistics from the intermittent one. The asymmetry between the
descent and the recovery of a crash follows from the correlated motion of the
particle. The frequent
long events, on the other hand, call for the intermittency of the small scales:
the same model, run on a local clock set by the measured fluctuations of the
strain rate, accounts for most of them without any adjustable parameter. 
The remaining discrepancy is concentrated at the end of long crashes, near
minima of the kinetic energy, where the simulations show a deceleration that
stays aligned against the velocity for longer than in the model; this is also the phase in
which the arrow of time is most pronounced.

The paper is organised as follows. Section~\ref{sec:dns} describes the
simulations and the definition of events, and Sec.~\ref{sec:arrow} establishes
the irreversibility of their timing and the features a model must explain.
Sections~\ref{sec:kinematics} and~\ref{sec:clock} present the time-reversible
models, first the kinematic and then the intermittent one, and
Sec.~\ref{sec:remains} examines what happens at the end of long crashes, where
the models fail. Section~\ref{sec:conclusions} summarises our conclusions.

\section{Simulations and definitions}
\label{sec:dns}
\subsection{Details of the simulation}
Our numerical investigations are based on direct numerical simulations (DNS)
of three-dimensional, incompressible, homogeneous and isotropic turbulence in
a periodic cubic domain of side $2\pi$. The Navier--Stokes equations are
solved with a pseudo-spectral method on $N^3=512^3$ grid points, with
aliasing errors removed by the $2/3$ rule (maximum resolved wavenumber
$k_{\max}=N/3$). Time is advanced with a second-order Adams--Bashforth
scheme, the viscous term being integrated exactly through an integrating
factor, with time step $\delta t=4\times10^{-4}$ and kinematic viscosity
$\nu=10^{-3}$. Energy is injected at large scales by a forcing with a constant energy injection \cite{dnsforcingpope} acting on the
Fourier modes in the two lowest wavenumber shells, $|\mathbf{k}|=1$ and $2$,
which maintains a statistically stationary state at a Taylor-scale Reynolds number $Re_\lambda \approx 220$.

The velocity field is used to track $N_p=10^6$ Lagrangian tracers. Their
velocities and velocity gradients are obtained by trilinear interpolation of
the Eulerian fields at the particle positions, which are advanced at every
time step of the flow. Along each trajectory we store the velocity
$\mathbf{u}$ and the velocity-gradient tensor $\partial_ju_i$ every
$\Delta t=0.008$ (every 20 steps), for $2500$ samples, with four
significant digits. Here, each stored snapshot is called a sample.

The mean energy dissipation rate, $\avg{\epsilon}=2\nu\avg{S_{ij}S_{ij}}$,
with $S_{ij}=\tfrac12(\partial_ju_i+\partial_iu_j)$ the strain-rate tensor
along the trajectories, sets the Kolmogorov scales: the time
$\taueta=(\nu/\avg{\epsilon})^{1/2}$ and the length
$\eta=(\nu^3/\avg{\epsilon})^{1/4}$. The sampling interval is therefore
$\Delta t=0.21\,\taueta$, and each trajectory covers $536\,\taueta$, about 26
Lagrangian integral times. The main parameters are listed in
Table~\ref{tab:dns}.

\begin{table}
\caption{Parameters of the DNS: grid points $N^3$, kinematic viscosity $\nu$,
number of tracers $N_p$, mean energy dissipation rate $\avg{\epsilon}$,
Kolmogorov time $\taueta$ and length $\eta$, resolution $k_{\max}\eta$,
root-mean-square velocity of one component $u'$, Taylor microscale
$\lambda=(15\nu u'^2/\avg{\epsilon})^{1/2}$ and Taylor-scale Reynolds number
$Re_\lambda=u'\lambda/\nu$; sampling interval $\Delta t$ and length of the
record $T$, both in units of $\taueta$.}
\label{tab:dns}
\begin{ruledtabular}
\begin{tabular}{|c|c|c|c|c|c|c|c|c|c|c|c|}
$N^3$ & $\nu$ & $N_p$ & $\avg{\epsilon}$ & $\taueta$ & $\eta$ & $k_{\max}\eta$ & $u'$ & $\lambda$ & $Re_\lambda$ & $\Delta t/\taueta$ & $T/\taueta$\\
\hline
$512^3$ & $10^{-3}$ & $10^6$ & $0.719$ & $0.0373$ & $6.1\times10^{-3}$ & $1.04$ & $1.23$ & $0.178$ & $220$ &  $0.21$ & $536$ \\
\end{tabular}
\end{ruledtabular}
\end{table}

Along each trajectory, the kinetic energy $E_k=|\mathbf{u}_k|^2/2$ is computed
at every sample $k$, and the Lagrangian power as its backward difference,
\begin{equation}
P_k=\frac{E_k-E_{k-1}}{\Delta t},
\label{eq:power}
\end{equation}
which approximates $P=\mathrm{d}E/\mathrm{d}t=\mathbf{u}\cdot\mathbf{a}$. 
From the velocity-gradient tensor we obtain the strain-rate and rotation-rate
tensors, $S_{ij}$ and $\Omega_{ij}=\tfrac12(\partial_ju_i-\partial_iu_j)$, the
invariants $Q=\tfrac12(\Omega_{ij}\Omega_{ij}-S_{ij}S_{ij})$ and
$R=-\tfrac13\partial_ju_i\,\partial_ku_j\,\partial_iu_k$, and the local
dissipation rate $\epsilon=2\nu S_{ij}S_{ij}$, which we characterise by its
logarithm,
\begin{equation}
\chi=\log\frac{S_{ij}S_{ij}}{\avg{S_{ij}S_{ij}}} .
\label{eq:chi}
\end{equation}

\subsection{Flights, crashes and their phases}
We refer to flights and crashes collectively as events. Events are defined directly from the sign of the power. A \emph{crash} is a
maximal run of consecutive samples with $P<0$, that is, a run bounded on both
sides by samples with $P>0$, and a \emph{flight} is, correspondingly, a maximal
run with $P>0$ ~\cite{xu2014flight,pumir2014redistribution} as illustrated in Fig.~\ref{fig:Pvst}(b) which zooms 
in on one of the trajectories shown in Fig.~\ref{fig:Pvst}(a). In terms of energy
[Fig.~\ref{fig:Pvst}(c)], a crash therefore runs from a local maximum of $E$ to a
local minimum, and a flight from a local minimum to a local maximum.

Within each event, the rate of energy exchange is itself far from uniform: it
grows in magnitude, reaches an extremum and then decays. It is therefore useful
to split each event at the extremum of $P$ into two phases. A crash consists of
a \emph{descent}, from its start to the minimum of $P$, the point of fastest
energy loss, and a \emph{recovery}, from there to its end. Similarly, a flight
consists of a \emph{rise}, from its start to the maximum of $P$, the point of
fastest energy gain, and a \emph{return}, from there to its end. This splitting
allows us to ask separately how quickly an event develops and how quickly it
relaxes.

Measuring these phases requires some care, since the events are defined on
discretely sampled data. Consider an event occupying samples $i,\dots,j$, with
its extremum at sample $m$. The event begins somewhere between samples $i-1$
and $i$, where $P$ changes sign, and ends somewhere between samples $j$ and
$j+1$. These zero crossings are not resolved by the sampled data; we therefore
place each of them midway between the two samples that bracket it. This is the
simplest choice that requires no interpolation, and, importantly, it treats the
two ends of an event identically, as the time-reversal test of
Sec.~\ref{sec:arrow} requires. The extremum, on the other hand, lies on a
sample and can occur anywhere within the event; the half samples thus come only
from the two crossings, one for each phase:
\begin{equation}
T_{\rm descent}=\big(m-i+\tfrac12\big)\Delta t,\quad
T_{\rm recovery}=\big(j-m+\tfrac12\big)\Delta t,
\label{eq:times}
\end{equation}
with $T_{\rm duration}=T_{\rm descent}+T_{\rm recovery}=(j-i+1)\Delta t$, and
the same definitions for rise and return. A crash consisting of a single
sample, for instance, has $T_{\rm descent}=T_{\rm recovery}=\Delta t/2$.
Events touching either end of the record are discarded, since their true start
or end is unknown. This yields $1.3\times10^8$ crashes, and as many flights, in
our simulations.

\subsection{Time reversal}
Time reversal is central to what follows, and it is useful to state precisely
how it acts on these events. Playing a trajectory backwards,
$\tilde{\mathbf{x}}(t)=\mathbf{x}(-t)$, reverses the velocity,
$\tilde{\mathbf{u}}(t)=-\mathbf{u}(-t)$, whereas the acceleration and the
energy keep their values at the mirrored time,
$\tilde{\mathbf{a}}(t)=\mathbf{a}(-t)$ and $\tilde E(t)=E(-t)$. The power, $P=\mathbf{u}\cdot\mathbf{a}$, contains one factor that changes sign
and one that does not, and therefore changes sign itself:
$\tilde P(t)=-P(-t)$. Thus, a crash played backwards is a flight, with its
phases in reverse order: its recovery becomes the flight's rise, and its
descent the flight's return.

This mapping determines which statistics a reversible flow must share. In a
statistically time-reversible flow, $P(t)$ and $-P(-t)$ have the same
statistics, so that the distribution of crash descents equals that of flight
returns, and the distribution of crash recoveries equals that of flight rises.
The descent and the recovery of the same crash, on the other hand, are related
by no symmetry of the flow, since none maps a crash onto itself with its phases
exchanged. Isotropy, in particular, reverses both the velocity and the
acceleration under the reflection $\mathbf{x}\to-\mathbf{x}$, and thus leaves
$P=\mathbf{u}\cdot\mathbf{a}$, and with it every crash, unchanged. A difference
between descent and recovery is therefore compatible with a fully reversible
flow, whereas a difference between crash descents and flight returns, or
between crash recoveries and flight rises, is a genuine signature of
irreversibility. Finally, the convention~(\ref{eq:times}) respects this
symmetry exactly: the crashes of $-P(-t)$, analysed with it, coincide sample by
sample with the flights of $P$, so that the analysis itself cannot create a
difference between the two.

\section{The arrow of time in the persistence of energy exchange}
\label{sec:arrow}
\subsection{Persistence distributions}
\begin{figure*}
    \centering
    \includegraphics[width=1.0\linewidth]{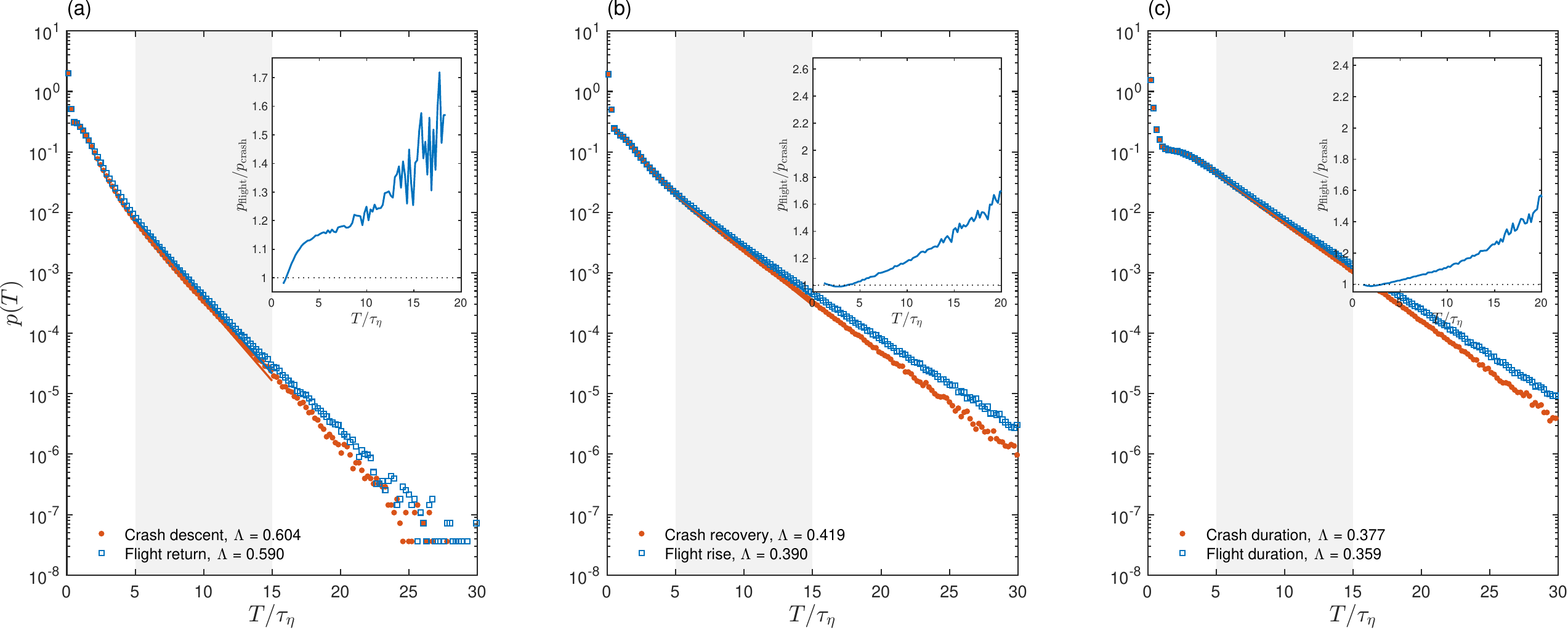}
    \caption{Persistence PDFs of crash phases and of their time-reversed
    counterparts in flights: (a) crash descent and flight return, (b) crash
    recovery and flight rise, (c) crash and flight duration. In a
    time-reversible flow the two PDFs in each panel would coincide. Shaded:
    the fit window $5$--$15\,\taueta$, with exponential fits
    $p\propto e^{-\Lambda T}$ (lines) and their rates in the legends. Insets:
    ratio of the flight PDF to the crash PDF, which would equal one at every
    $T$ in a time-reversible flow (dotted), for bins with at least 100 events
    in both PDFs.}
    \label{fig:arrow}
\end{figure*}

We begin with the distributions of the times defined in
Eq.~(\ref{eq:times}). Figure~\ref{fig:arrow} shows their probability density
functions (PDFs), for crashes and for flights. All of them share a simple
form: beyond a few Kolmogorov times, they decay exponentially,
\begin{equation}
p(T)\propto e^{-\Lambda T},
\label{eq:tail}
\end{equation}
over several decades. Exponential persistence tails are generic for
stationary Gaussian processes whose correlations decay sufficiently
fast~\cite{newell1962zero,satya1996nontrivialexponent}; in the present context,
the rate $\Lambda$ of the exponential is the quantity of interest. Each distribution can therefore be characterised by a
single number, its tail rate $\Lambda$, which, as we shall see, depends somewhat on the range of $T$ over which it is measured. A larger $\Lambda$ corresponds to a
steeper tail, and hence to fewer long events; a smaller $\Lambda$ corresponds
to a shallower tail, and hence to more of them.

We obtain $\Lambda$ from a least-squares fit of $\log p$ to
Eq.~(\ref{eq:tail}). In this fit, each bin is weighted by the number of events
it contains, so that well-populated bins count for more than sparsely
populated ones. Since $\Lambda$ depends on the fitting range, we repeat the
fit in three windows, $3$--$9$, $5$--$15$ and $8$--$24\,\taueta$. Throughout this
paper, the window $5$--$15\,\taueta$ serves as our reference.

Consider first the two phases of a \emph{crash}. In the reference window, we find
$\Lambda\taueta=0.604$ for the descent and $0.419$ for the recovery, and
$0.377$ for the duration of the crash as a whole. The corresponding mean
values are $0.81$, $1.20$ and $2.00\,\taueta$. The means and the tail rates
describe different parts of the distributions: the means are dominated by the
many short events, whereas the tail rates describe the long ones. Both,
however, lead to the same conclusion. The descent is markedly shorter than the
recovery: its mean is about two-thirds of that of the recovery, and its tail
decays $44\%$ faster ($\Lambda_{\rm descent}/\Lambda_{\rm recovery}=1.44$).

At face value, this difference suggests an arrow of time, since a crash
develops quickly and relaxes slowly. As shown in Sec.~\ref{sec:dns}, however,
such a difference is compatible with a fully time-reversible flow; the proper
test compares each crash phase with its time-reversed counterpart in flights.

\subsection{The time-reversal test}
Figure~\ref{fig:arrow} makes this comparison directly: crash descents with flight returns in panel~(a), crash
recoveries with flight rises in panel~(b), and the durations of crashes and
flights in panel~(c).

The comparison reveals a systematic difference. In every panel, the flight PDF
lies above the crash PDF in the tail. In other words, at a given length, a
long phase of energy gain is more probable than the corresponding phase of
energy loss. The insets make this difference easier to see. They show the
ratio of the flight PDF to the crash PDF, which would equal one at every $T$
in a time-reversible flow; instead, this ratio grows steadily with the length
of the events.

The tail rates quantify this difference. In the reference window, they are
$0.604$ for crash descents against $0.590$ for flight returns, $0.419$ for
crash recoveries against $0.390$ for flight rises, and $0.377$ against $0.359$
for the durations. In each pair, the flight has the smaller tail rate; long
energy gains are thus more frequent than the corresponding long energy losses.
Table~\ref{tab:arrow} lists the relative difference
$(\Lambda_{\rm crash}-\Lambda_{\rm flight})/\Lambda_{\rm flight}$ for all
three windows. Three features of this difference stand out. First, it is
positive in every case, with values between $2$ and $9\%$. Second, it grows
with the length of the events considered, from the window $3$--$9\,\taueta$ to
the window $8$--$24\,\taueta$. Third, it is largest for the pair
recovery/rise, that is, for the phases adjacent to a minimum of the kinetic
energy.

\begin{table}
\caption{Relative difference of the tail rates of crash phases and of
their time-reversed counterparts in flights,
$(\Lambda_{\rm crash}-\Lambda_{\rm flight})/\Lambda_{\rm flight}$ in percent, for
three fit windows: mean and standard error over ten groups of $10^5$
particles. The uncertainty due to variations between independent
stretches of the flow is larger; see text and Fig.~\ref{fig:robust}.}
\label{tab:arrow}
\begin{ruledtabular}
\begin{tabular}{cccc}
window ($\taueta$) & descent/return & recovery/rise & duration\\
\hline
$3$--$9$   & $2.08\pm0.07$ & $5.45\pm0.06$ & $3.99\pm0.03$\\
$5$--$15$  & $2.4\pm0.10$ & $7.42\pm0.07$ & $5.00\pm0.05$\\
$8$--$24$  & $4.6\pm0.4$ & $9.1\pm0.1$ & $7.55\pm0.05$\\
\end{tabular}
\end{ruledtabular}
\end{table}

Is this difference robust? Appendix~\ref{app:robust} tests it
in four ways, summarised here. The difference is positive in each of ten
groups of $10^5$ particles, and in both halves of the record. Taking the
spread between the two halves as the uncertainty, it is significant at about
five standard deviations for the pair descent/return, the weakest of the
three, and at about eight or more for the pairs recovery/rise and duration.
When the trajectories are sampled two or three times less often, the
difference keeps its sign and its pattern, but the tail rates themselves
decrease: a brief flight between two crashes, for instance, may fall between
two samples, so that the two crashes merge into a single, longer one.
Absolute tail rates therefore refer to our sampling interval,
$\Delta t=0.21\,\taueta$, at which every comparison in this paper, including
those with the models of Sec.~\ref{sec:kinematics}, is made. Finally,
time-reversible models processed in the same way show no difference between
crashes and flights, so that the analysis does not create it. All these
uncertainties describe a single flow realisation; the variability between
independent realisations is likely to be larger. We conclude that the
persistence of Lagrangian energy gains and losses is irreversible, weakly but
measurably, and most clearly in the phases adjacent to minima of the kinetic
energy.

\subsection{How events are organised in time}
Beyond this small difference between crashes and flights, the distributions
in Fig.~\ref{fig:arrow} share two further properties. Both are common to
crashes and flights, and both reveal how events are organised in time.

The first property concerns the tails. An exponential tail has a simple
meaning. Once an event has lasted a few Kolmogorov times, the probability that
it ends within the next short interval is, to a first approximation,
independent of how long it has already lasted. In this sense, an event
carries little memory. 

Long events are, moreover, frequent. More than a tenth of all
crashes ($11.6\%$) last longer than $5\,\taueta$, and $1.8\%$ last longer than
$10\,\taueta$, that is, longer than five times the mean crash duration; as we
shall see in Sec.~\ref{sec:kinematics}, this is far more than a Gaussian process with the same
velocity autocorrelation produces.

A closer look, however, refines this picture. For the descent and the
recovery, the tails become shallower for longer events. Between the windows
$3$--$9$ and $8$--$24\,\taueta$, the tail rate of the descent decreases from
$0.715$ to $0.560$, and that of the recovery from $0.480$ to $0.395$. The tail
rate of the duration, on the other hand, stays nearly constant. For the two
phases, then, the longer a phase has lasted, the less likely it is to end
soon. It is as if the longest events took place under conditions in which
everything happens more slowly.

The second property concerns the two phases of the same event. Each crash has
a descent time, $T_{\rm descent}$, and a recovery time, $T_{\rm recovery}$, and
it is natural to ask how the two are related. Does a long descent tend to be
followed by a long recovery?

\begin{figure*}
    \centering
    \includegraphics[width=1.0\linewidth]{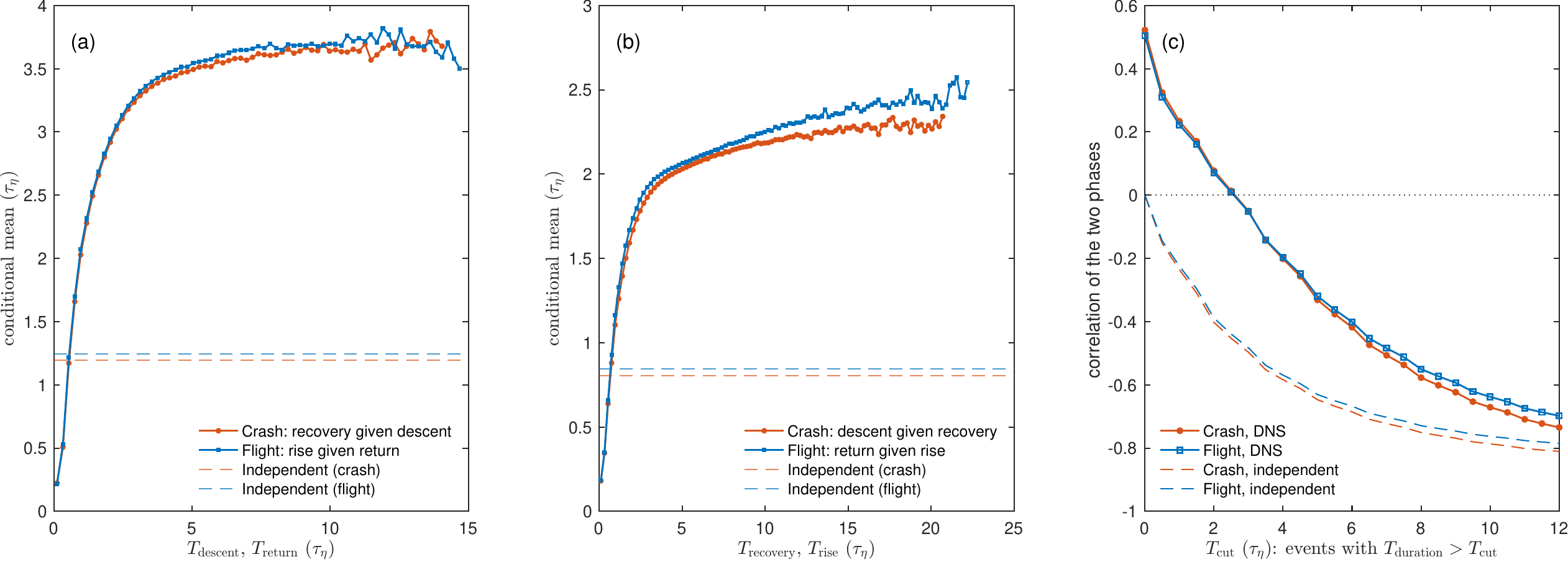}
    \caption{Coupling between the two phases of an event. (a) Mean recovery
    time of crashes with a given descent time, and its time-reversed
    counterpart, the mean rise time of flights with a given return time.
    (b) Mean descent time of crashes with a given recovery time, and mean
    return time of flights with a given rise time. Dashed: the values for
    independent phases, equal to the overall means. (c) Correlation
    coefficient of the two phases for events longer than $T_{\rm cut}$
    (symbols), and for independent phases with the same threshold (dashed),
    obtained by pairing phase times drawn independently from their measured
    distributions.}
    \label{fig:coupling}
\end{figure*}

To answer this, Fig.~\ref{fig:coupling}(a) shows the mean recovery time of all
crashes with a given descent time. If the two phases were independent, this
conditional mean would be the same for every descent time, equal to the
overall mean recovery, $1.20\,\taueta$ (dashed line). Instead, it rises
steeply with the descent. For descents longer than $5\,\taueta$, it levels off
at about $3.55\,\taueta$, three times the overall mean. The coupling also holds
in the opposite direction. Figure~\ref{fig:coupling}(b) shows the mean descent
time of all crashes with a given recovery time, and this, too, grows steadily
with the recovery. Over all crashes, the Pearson correlation coefficient of the two
phases is $+0.52$; over all flights, it is $+0.50$. A long phase is thus, on
average, accompanied by a long partner.

For long events, however, the correlation coefficient must be read with care.
Figure~\ref{fig:coupling}(c) shows it for events whose duration exceeds a
threshold $T_{\rm cut}$. As $T_{\rm cut}$ increases, the correlation decreases
and eventually becomes negative. At face value, this suggests that the two
phases of long events are anticorrelated. Much of this trend, however, is a
consequence of the selection itself. If the duration must exceed
$T_{\rm cut}$, a short descent must be compensated by a long recovery, and vice
versa; even independent phases then become anticorrelated.

To separate this effect from a genuine coupling, we construct a baseline. We
pair descent and recovery times drawn independently from their measured
distributions, and apply the same threshold. The resulting correlation, shown
by the dashed curves, is the value expected for independent phases. The DNS
lies well above this baseline at every threshold. For crashes longer than
$5\,\taueta$, the correlation is $-0.33$ in the DNS against $-0.65$ for
independent phases; for crashes longer than $10\,\taueta$, it is $-0.67$
against $-0.79$. The two phases of a long event are thus more alike than
chance alone would make them.

The two curves in each panel of Fig.~\ref{fig:coupling} carry one further
piece of information. They are related by time reversal: the recovery of a
crash that follows a descent of given length corresponds to the rise of a
flight that precedes a return of the same length. In a time-reversible flow,
the crash and flight curves would therefore coincide. They do so reasonably in
panel~(a), but separate strongly in panel~(b) for long events, a further trace of the
irreversibility found above.

Taken together, the two properties point in the same direction: the
flattening of the tails, and the coupling of the phases, which suggests that
these slow conditions persist over the whole event. Both are consistent with a
picture in which something that varies slowly compared with the duration of
an event sets a common pace for both of its phases: an event that develops
slowly also relaxes slowly.

These observations bring us back to the signals of Fig.~\ref{fig:Pvst}. Along
a single trajectory, $P(t)$ looks random and is practically unpredictable,
with intense bursts separated by long, quiet stretches; yet its statistics,
the persistence distributions, their tails and the coupling of the phases,
are reproducible. This suggests describing the velocity of a particle as a
random process, and asking how much of what we have found such a
description can reproduce: which properties follow from how the velocity
of a particle decorrelates in time, which require the slowly varying
surroundings suggested above, and which, like the difference between
crashes and flights, lie beyond any description that is symmetric in
time.

\section{Gaussian models of the particle velocity}
\label{sec:kinematics}
\subsection{Ground rules and calibration targets}

We begin with the simplest class of random processes for the velocity,
Gaussian processes. A stationary Gaussian process is completely determined by
its mean and its autocorrelation function, which makes it the natural starting
point: it contains the information on how the velocity decorrelates in time,
and nothing more. It is therefore useful to ask how much of the persistence
statistics of Sec.~\ref{sec:arrow} such processes can reproduce.

For this comparison to be fair, three choices are made once and for all, and
applied to every model in this paper:

\begin{enumerate}
    \item We model the velocity rather than the power. The energy
    $E=|\mathbf{u}|^2/2$ then stays positive and stationary, and $P$ is its time
    derivative, exactly as in the DNS. A process constructed directly for $P$
    would guarantee neither property: its time integral, the energy, could drift
    or even become negative.
    \item We fix every parameter of a model from statistics of the DNS other
    than the persistence data. The persistence statistics of a model are thus
    genuine predictions, rather than the outcome of a fit.
    \item We treat the output of a model exactly like the DNS. Its velocities are
    sampled at the same interval $\Delta t$ and rounded to four significant
    digits, $P$ is computed from Eq.~(\ref{eq:power}), and events are identified
    with the same conventions. This last point matters, since absolute tail rates
    depend on the sampling interval (Sec.~\ref{sec:arrow}).
\end{enumerate}

\begin{figure*}
    \centering
    \includegraphics[width=1.0\linewidth]{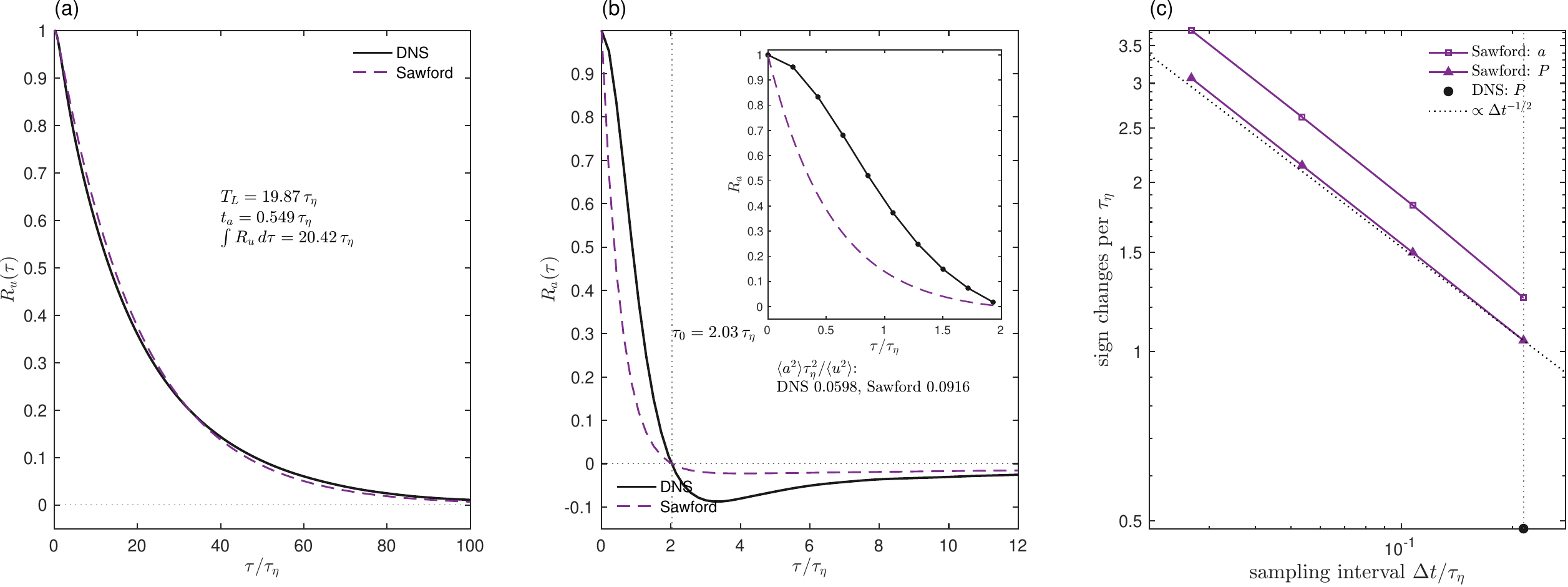}
    \caption{Velocity and acceleration statistics in the DNS and in the calibrated Sawford model. (a) Velocity
    autocorrelation $R_u$. (b) Acceleration autocorrelation $R_a$; its zero
    crossing, $\tau_0=2.03\,\taueta$, is matched by construction. Inset: $R_a$ at
    small lags, DNS samples as points, flat at $\tau=0$ in the DNS (smooth
    acceleration) and with a cusp in the model (rough acceleration). (c) Sign
    changes per $\taueta$ of one acceleration component and of $P$ in the
    Sawford model, simulated exactly at decreasing sampling intervals, against
    $\Delta t^{-1/2}$ (black dotted line), and the sign changes of $P$ in the DNS at its
    sampling interval (filled circle; the gray dotted vertical line marks this interval).}
    \label{fig:RuRa}
\end{figure*}

What statistics must such a model reproduce? Since
$P=\mathbf{u}\cdot\mathbf{a}$, the sign of $P$ depends on both the velocity
and the acceleration; a model must therefore capture how each of them evolves
in time. For the velocity, the basic statistic is its Lagrangian
autocorrelation,
\begin{equation}
R_u(\tau)=\frac{\avg{u_i(t)\,u_i(t+\tau)}}{\avg{u_i^2}},
\label{eq:Ru}
\end{equation}
computed per component and averaged over the three components. For the
acceleration, the corresponding statistic is its autocorrelation, $R_a$. The
two are closely related. Since $\mathbf{a}=\mathrm{d}\mathbf{u}/\mathrm{d}t$,
stationarity gives $\avg{a_i(t)a_i(t+\tau)}=-\avg{u_i^2}R_u''(\tau)$; the
acceleration autocorrelation is therefore fixed by the curvature of $R_u$,
\begin{equation}
R_a(\tau)=\frac{R_u''(\tau)}{R_u''(0)},\qquad
\avg{a_i^2}=-\avg{u_i^2}R_u''(0).
\label{eq:Ra}
\end{equation}
A model with the correct $R_u$ at all lags thus also has the correct $R_a$.
Both autocorrelations are shown in Fig.~\ref{fig:RuRa}.

In the DNS, the integral of $R_u$ up to its first zero crossing is
$20.4\,\taueta$; this is the Lagrangian integral time. The acceleration
decorrelates much faster: $R_a$ crosses zero at $\tau_0=2.03\,\taueta$, and
then shows a weak negative lobe, reaching about $-0.09$ near $3\,\taueta$. The
acceleration variance, relative to that of the velocity, is
$\avg{a_i^2}\taueta^2/\avg{u_i^2}=0.060$.

One further property of $R_a$, easily overlooked, will prove decisive. At
small lags, $R_a$ is flat [inset of Fig.~\ref{fig:RuRa}(b)]: its slope
vanishes at $\tau=0$. This indicates that the acceleration is a smooth
function of time, rather than a rough one. As we shall see, it is this
small-lag shape of $R_a$, more than its overall timescale, that controls how
often $P$ changes sign.

\subsection{The Sawford model}

A well-established model built on exactly these quantities is the
second-order Lagrangian stochastic model of
Sawford~\cite{sawford1991reynolds}, widely used in studies of turbulent
dispersion and extended in later models of the Lagrangian
acceleration~\cite{pope2002stochastic,lamorgese2007conditionally}. It is a natural first candidate: it describes the velocity and
the acceleration of a fluid particle together, with one timescale for each.
In this model, the acceleration of each velocity component evolves under
three influences. It relaxes on a short time $t_a$; a restoring term,
proportional to the velocity, keeps the velocity from wandering off on a long
time $T_L$; and it is driven by white noise:
\begin{equation}
\mathrm{d}u=a\,\mathrm{d}t, \qquad
\mathrm{d}a=-\Big(\frac{1}{T_L}+\frac{1}{t_a}\Big)a\,\mathrm{d}t
-\frac{u}{T_Lt_a}\,\mathrm{d}t
+\sqrt{\frac{2\avg{u^2}(T_L^{-1}+t_a^{-1})}{T_Lt_a}}\,\mathrm{d}W,
\label{eq:sawford}
\end{equation}
where $\mathrm{d}W$ is the increment of a Wiener process.

The velocity and acceleration autocorrelations of this model take a simple
form,
\begin{equation}
R_u(\tau)=\frac{T_Le^{-\tau/T_L}-t_ae^{-\tau/t_a}}{T_L-t_a},\qquad
R_a(\tau)=\frac{T_Le^{-\tau/t_a}-t_ae^{-\tau/T_L}}{T_L-t_a}.
\label{eq:sawfordcorr}
\end{equation}
Both are sums of two exponentials, one decaying on $T_L$ and the other on
$t_a$. The two timescales can therefore be fixed from the DNS without any
fitting, using two exact properties of Eq.~(\ref{eq:sawfordcorr}). The
integral of $R_u$ equals $T_L+t_a$, and $R_a$ crosses zero at
$\tau_0=T_Lt_a\ln(T_L/t_a)/(T_L-t_a)$. Matching these to the DNS values,
$20.4\,\taueta$ and $2.03\,\taueta$, gives $T_L=19.87\,\taueta$ and
$t_a=0.549\,\taueta$. So calibrated, the model reproduces the velocity
autocorrelation closely [Fig.~\ref{fig:RuRa}(a)], as it was designed to.

Before turning to persistence, it is useful to note one property that the
Sawford model shares with every stationary Gaussian process: it is
time-reversible. Such a process is completely determined by its mean and its
covariance. For independent, isotropic components,
$\avg{u_i(t)u_j(t+\tau)}=\delta_{ij}C(\tau)$ with $C(\tau)=C(-\tau)$, and the
reversed process, $\tilde{\mathbf{u}}(t)=-\mathbf{u}(-t)$, has the same mean
and the same covariance; it therefore has the same statistics. By
construction, then, crashes and time-reversed flights have identical
statistics in this model. Its role is thus to test the properties of the
persistence statistics that are independent of the arrow of time, such as the
asymmetry between descent and recovery, and the tails of the distributions.
How well does it reproduce them?

The answer is: poorly. We simulate the model exactly at the DNS sampling
(Appendix~\ref{app:models}) and analyse its output as described above. The
model produces $279$ crashes per particle, against $130$ in the DNS. Its
crashes are correspondingly short, with a mean duration of $0.96\,\taueta$
against $2.0\,\taueta$. Their tails decay between $3.5$ and $3.8$ times too
fast, and crashes longer than $10\,\taueta$ practically never occur
(Fig.~\ref{fig:null}).

Where does the model go wrong? The problem lies in the rate of change of the
velocity, rather than in the velocity itself. Both correlations in
Eq.~(\ref{eq:sawfordcorr}) equal one at $\tau=0$, but they approach this
value differently. The velocity autocorrelation has zero slope at the origin,
$R_u'(0)=0$. The acceleration autocorrelation, on the other hand, has a finite
slope, $R_a'(0^+)=-(T_L^{-1}+t_a^{-1})$. Driven by white noise, the
acceleration is continuous but not differentiable, and $R_a$ has a cusp at
the origin, where the DNS has a flat top [inset of
Fig.~\ref{fig:RuRa}(b)]. The acceleration of the model is thus rough where
that of the DNS is smooth. Its variance,
$\avg{a^2}\taueta^2/\avg{u^2}=1/(T_Lt_a)=0.092$, is moreover $53\%$ larger
than in the DNS.

Why should the roughness of the acceleration matter so much? The power
$P=\mathbf{u}\cdot\mathbf{a}$ changes sign when the projection of the
acceleration on the velocity does. The number of sign changes of a signal
is, in turn, controlled by the small-lag shape of its autocorrelation. For a
stationary Gaussian signal $x(t)$, Rice's formula~\cite{rice1944mathematical}
gives the number of zero crossings per unit time,
\begin{equation}
\nu_0=\frac{1}{\pi}\sqrt{-\frac{R_x''(0)}{R_x(0)}}.
\label{eq:rice}
\end{equation}
This rate is finite only if $R_x$ is twice differentiable at the origin; the
zero crossings of turbulent signals, and the applicability of Rice's formula
to them, are discussed in Ref.~\cite{Sreenivasan_Prabhu_Narasimha_1983}. For
the cusped $R_a$ of the Sawford model, this condition fails, and the number
of sign changes diverges in continuous time. In sampled data, the divergence
appears as a dependence on the sampling interval: the number of sign changes
per unit time grows as $\Delta t^{-1/2}$.

Simulating the model at ever finer sampling confirms this
[Fig.~\ref{fig:RuRa}(c)]. Each time $\Delta t$ is halved, from $0.21$ down to
$0.027\,\taueta$, the number of sign changes of both $a$ and $P$ is
multiplied by $1.42$--$1.46$, close to the expected $\sqrt2\approx1.41$. At the
DNS sampling, the model's $1.04$ sign changes of $P$ per $\taueta$ account
exactly for its $279$ crashes per particle: over a record of $536\,\taueta$,
they amount to about $557$ sign changes, and each crash begins and ends with
one.

The Sawford model thus gets the slow part of the motion right and the fast
part wrong; the persistence of $P$, on the other hand, is decided by the fast
part. Matching $R_u$ and the zero crossing of $R_a$ is therefore
insufficient. What controls the sign changes of $P$ is the small-lag shape of
$R_a$, that is, the smoothness of the acceleration.

\subsection{The Gaussian surrogate}\label{subsec:surrogate}
This suggests a natural remedy: keep the Gaussian framework, but replace the
two-parameter correlation of the Sawford model by the measured one, flat top
included. We define the \textit{Gaussian surrogate} as the stationary Gaussian process
with independent components and the measured covariance,
\begin{equation}
\avg{u_i(t)\,u_j(t+\tau)}=\delta_{ij}\,C_u(\tau),\qquad
C_u(\tau)=\avg{u^2}\,R_u^{\rm DNS}(\tau).
\label{eq:surrogate}
\end{equation}
By Eq.~(\ref{eq:Ra}), the surrogate then also has the measured $R_a$,
including its flat top. Since a Gaussian process is completely determined by
its covariance, Eq.~(\ref{eq:surrogate}) defines the model uniquely, with no
free parameter. Like the Sawford model, it is time-reversible. 
Smooth Gaussian models of the Lagrangian velocity have been proposed before.
Viggiano \emph{et al.}~\cite{viggiano2020modelling} generalise the Sawford
model to infinitely many embedded layers, obtaining an infinitely
differentiable process as the stationary solution of a causal stochastic
differential equation, and add intermittency through a multifractal random
walk~\cite{bacry2001multifractal}. The surrogate used here takes a
different route: it has no dynamical equation, and its covariance is taken
directly from the DNS, so that it isolates the effect of the measured
second-order statistics on the persistence of the power.

The surrogate has a simple interpretation in terms of frequencies. With the
Lagrangian frequency spectrum
$\Phi_u(\omega)=\int C_u(\tau)e^{-i\omega\tau}\,\mathrm{d}\tau$, each velocity
component is a superposition of independent random oscillations,
\begin{equation}
u(t)=\sum_k\big[A_k\cos(\omega_kt)+B_k\sin(\omega_kt)\big],\qquad
A_k,B_k\sim N\!\Big(0,\frac{\Phi_u(\omega_k)\,\delta\omega}{\pi}\Big).
\label{eq:oscillations}
\end{equation}
Each frequency $\omega_k$ carries the energy that the DNS spectrum assigns to
it, with a random amplitude and phase. Equivalently, the surrogate is white
noise passed through a filter $g$ with $\hat g(\omega)=\sqrt{\Phi_u(\omega)}$.

In this language, the Sawford model is the special case of a rational
spectrum, $\Phi_u\propto[(1+\omega^2T_L^2)(1+\omega^2t_a^2)]^{-1}$. This spectrum
decays as $\omega^{-4}$ at high frequencies. The integral
$\int\omega^4\Phi_u\,\mathrm{d}\omega$, which sets the rate of sign changes of
the acceleration through Eq.~(\ref{eq:rice}), therefore diverges. The
surrogate, built on the measured correlation, inherits instead the smooth
acceleration of the DNS. It gives up the Markovian structure of the Sawford
model in exchange for exactly the right second-order statistics. In practice,
it is generated by circulant embedding, the discrete form of
Eq.~(\ref{eq:oscillations}); the details, and a check of its velocity
autocorrelation against the DNS, are given in Appendix~\ref{app:models}.

\begin{figure*}
    \centering
    \includegraphics[width=1.0\linewidth]{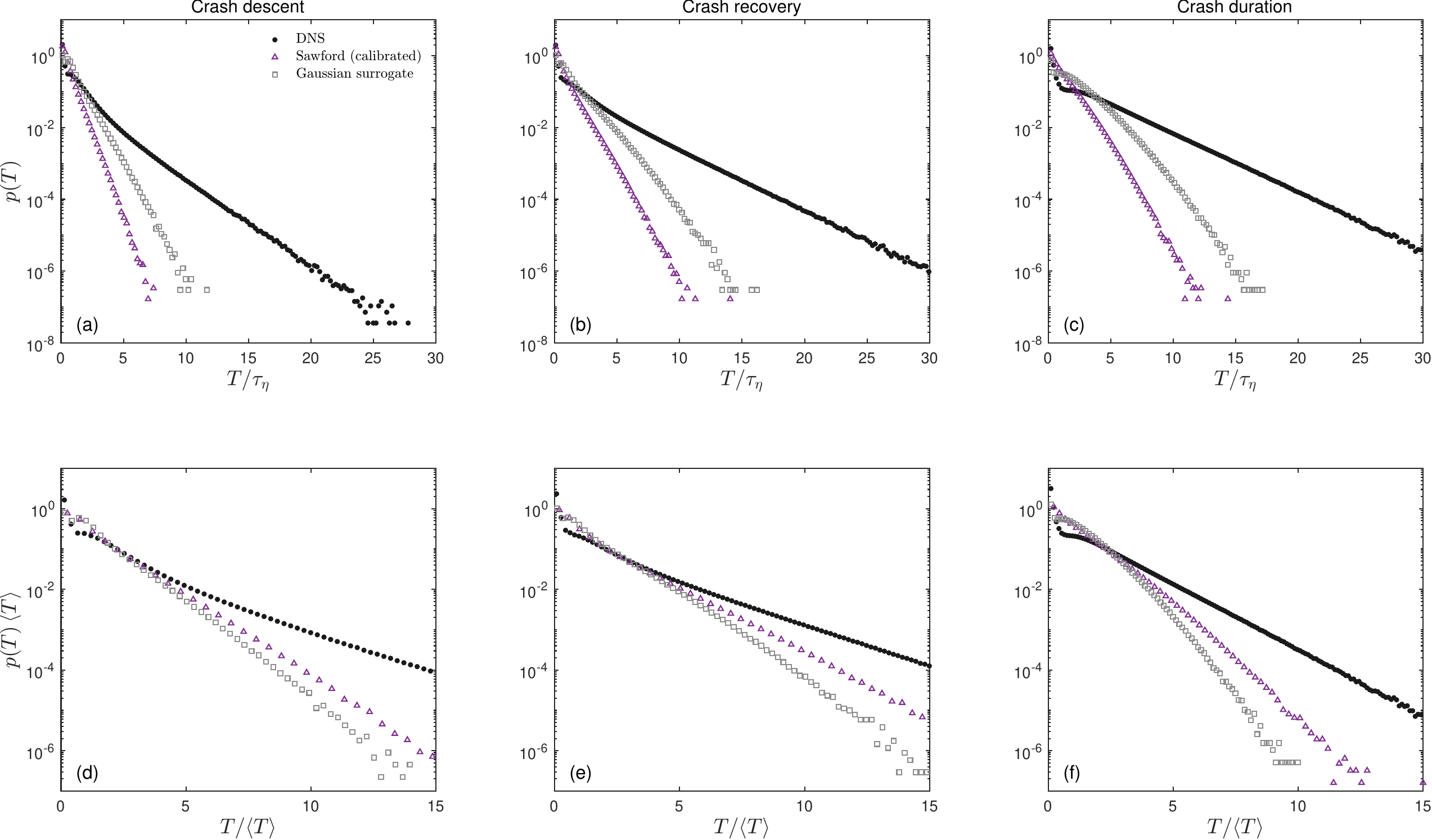}
    \caption{Crash persistence in the DNS and in two time-reversible models:
    the calibrated Sawford model (rough acceleration) and the Gaussian
    surrogate (the measured velocity autocorrelation, smooth acceleration, Sec.~\ref{subsec:surrogate}).
    (a)--(c) PDFs of descent, recovery and duration. (d)--(f): the same,
    rescaled by their means.}
    \label{fig:null}
\end{figure*}

With the smoothness of the acceleration right, the event counts fall into
place: the surrogate produces 155 crashes per particle (DNS: 130), with
mean descent, recovery and duration $7$, $19$ and $14\%$ shorter than in the DNS
(Fig.~\ref{fig:null}). More remarkably, it reproduces the asymmetry between
descent and recovery, $\Lambda_{\rm descent}/\Lambda_{\rm recovery}=1.52$ against
$1.44$ in the DNS ($1.56$ against $1.49$ in the window $3$--$9\,\taueta$). The
asymmetry that a first look at Fig.~\ref{fig:Pvst}(b) suggests as an arrow
of time is therefore kinematic: a crash begins at a maximum and ends at a
minimum of $E$ [Fig.~\ref{fig:Pvst}(c)], and near a minimum, where the
particle is slow, $P$ lingers close to zero, whichever way time runs.

Where the surrogate fails is in the tails. They decay 2.4 times too fast
($\Lambda\taueta=1.50$, $0.98$ and $0.89$ against $0.60$, $0.42$ and $0.38$), and
crashes longer than $10\,\taueta$ are 61 times rarer than in the DNS. The
panels (d)--(f) of Fig.~\ref{fig:null} show that this is not a matter of timescale:
rescaled by their means, the PDFs of the surrogate do not collapse onto
those of the DNS, whereas those of the surrogate and of the Sawford model
nearly collapse onto each other. The rough acceleration of the Sawford
model mainly changes the timescale of the sign changes; both models, being
Gaussian, miss the shape of the distributions.

To summarise this section: the Sawford model showed that the persistence
of $P$ is controlled by the smoothness of the acceleration, and the
Gaussian surrogate, which has the measured velocity correlation and hence
a smooth acceleration, reproduces the statistics of the short events, which make up the bulk of the distributions,
and the asymmetry between descent and recovery. Both models are
time-reversible, and processed exactly like the DNS, neither shows any
difference between crashes and time-reversed flights
(Appendix~\ref{app:robust}). What they fail to reproduce
therefore points to physics they do not contain. Apart from the arrow of
time, this is above all the heavy tails: within Gaussian processes with the
measured correlations nothing is left to adjust, so the long events
require physics beyond the second-order statistics of the velocity. We turn to it in the
next section.

\section{Long events and a local clock}
\label{sec:clock}
\subsection{Long events live in quiet regions}
To find the physics behind the long events, we return to the DNS.
Section~\ref{sec:arrow} already offers two clues: the tails of the descent
and the recovery become shallower for longer events, and the two phases of a
long event are more alike than chance would make them. Both suggest that
something varying slowly compared with the event sets a common pace for both
phases. What could this slowly varying quantity be?

\begin{figure}[b]
    \centering
    \includegraphics[width=1.0\linewidth]{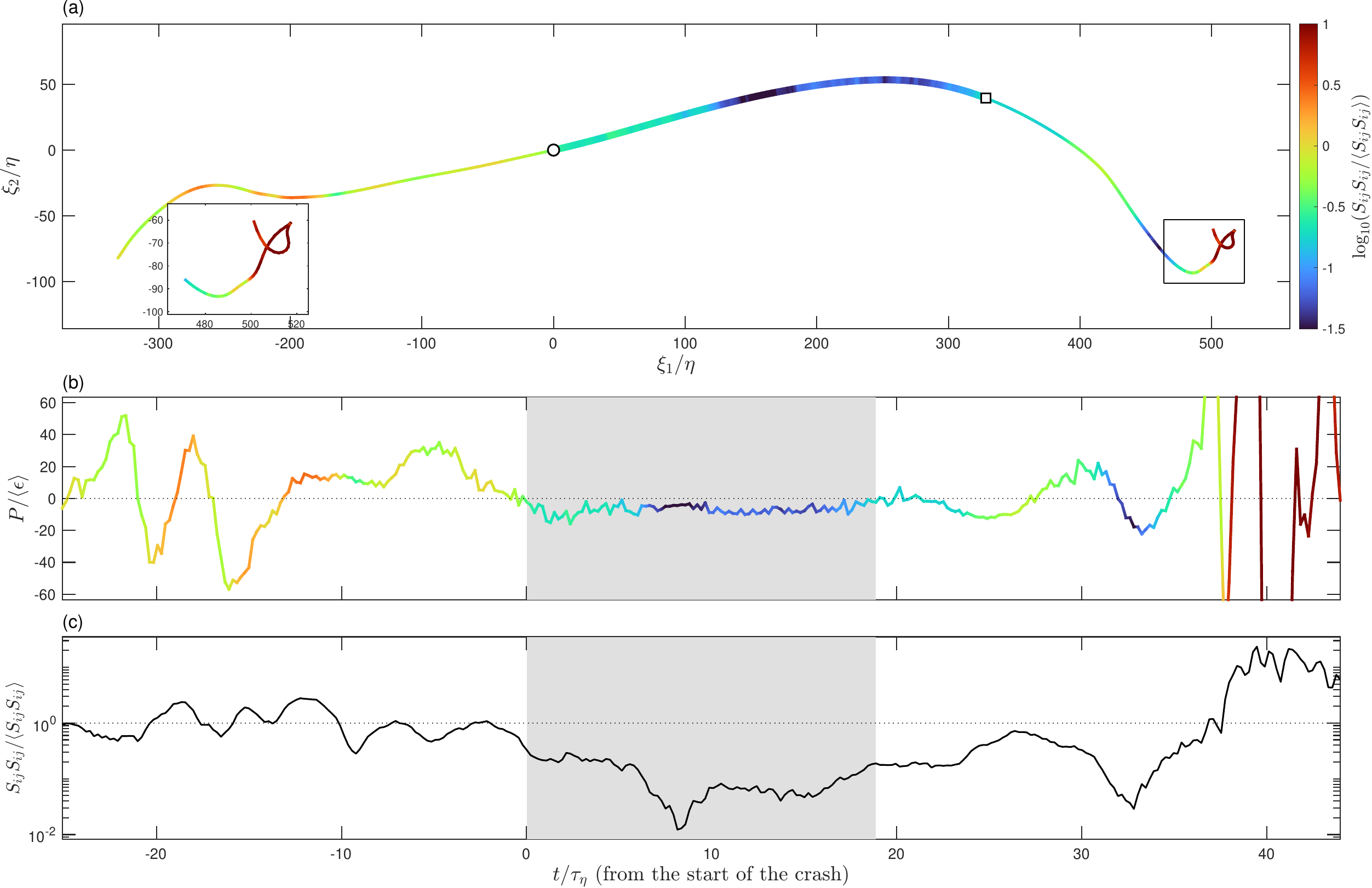}
    \caption{Trajectory of one tracer over $69\,\taueta$,
    including a crash of $19\,\taueta$ (shaded). (a) Its path, projected onto
    the plane of its largest extent, in units of the Kolmogorov length $\eta$
    and coloured by the local strain; the crash is drawn thicker, from its
    start (circle) to its end (square). Inset: the most active stretch,
    $34<t/\taueta<44$ (outlined). (b) Lagrangian power, coloured by the local
    strain; in the active stretch the bursts extend beyond the axis, to
    $-391$ and $+240\,\avg{\epsilon}$. (c) Local strain relative to its mean.}
    \label{fig:trajectory}
\end{figure}

A natural candidate is the intensity of the small-scale motion around the
particle, which varies strongly from place to place in a turbulent flow. We
measure it by the local strain rate, $S_{ij}S_{ij}$, or equivalently by the
local dissipation rate, $\epsilon=2\nu S_{ij}S_{ij}$, recorded along every
trajectory. This candidate leads to a simple and testable prediction. If long
events occur where the small scales are quiet, the strain experienced during
an event should decrease with its duration.

Before testing this prediction statistically, it is useful to see it at work
along a single trajectory (Fig.~\ref{fig:trajectory}). The tracer shown there
undergoes a long crash and, later, passes through a region of intense
small-scale activity. The two stretches look very different.

Consider first the crash, which lasts $19\,\taueta$ (shaded). Throughout it,
the strain around the particle stays between about $0.01$ and $0.3$ of its
mean [panel~(c)]: the particle is in a quiet region. Its path is a long,
gently curving arc [the thick segment in panel~(a)]. The power, too, remains
weak. It lingers below zero, between $-16$ and $-1\,\avg{\epsilon}$
[panel~(b)], small compared with the values it reaches later along the same
trajectory.

Consider next the active stretch. Some $15\,\taueta$ after the crash ends, the
same particle enters a region where the strain rises to $10$--$20$ times its
mean. There, its path curls tightly [inset of panel~(a)], turning about twelve
times faster than during the crash, at a similar speed, as expected where
the normal acceleration, and hence the curvature of the
path~\cite{braun2006geometry,xu2007curvature}, is large. The power changes sign
repeatedly, in bursts of hundreds of $\avg{\epsilon}$. Along this trajectory,
quiet surroundings thus accompany one long event, and active surroundings many
short ones.

\begin{figure}[b]
    \centering
    \includegraphics[width=1.0\linewidth]{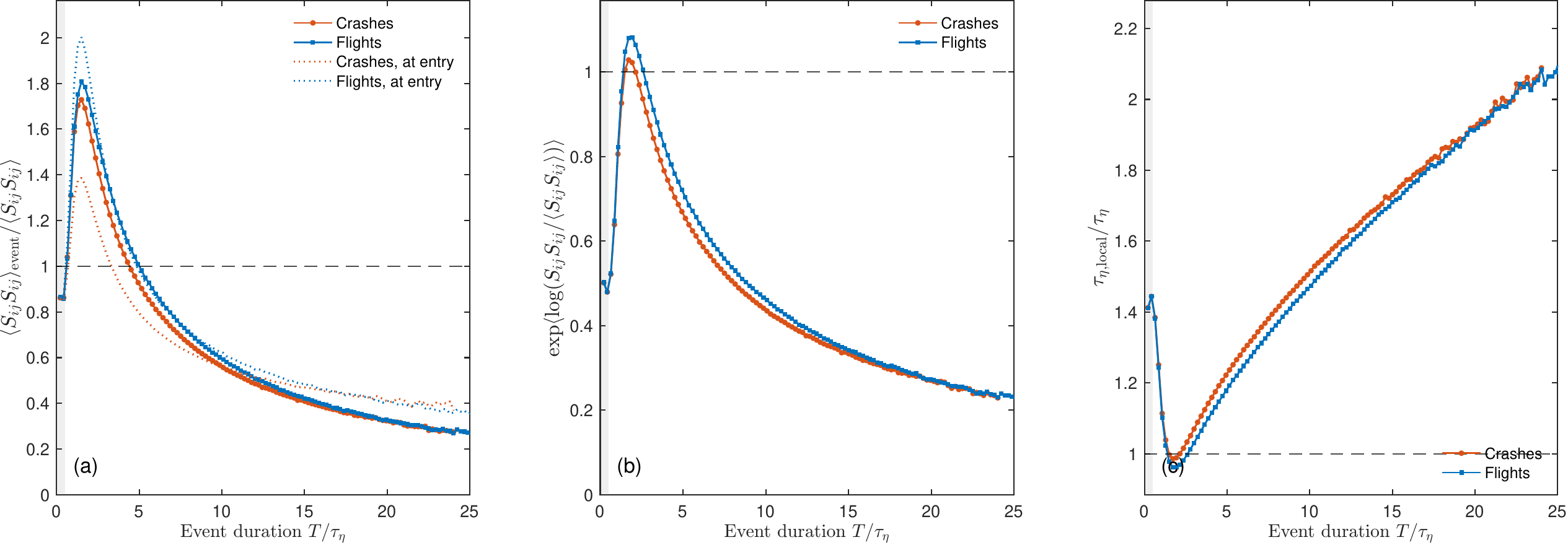}
    \caption{Local strain along crashes and flights of different durations. (a) Strain $S_{ij}S_{ij}$
    averaged over each event (solid) and at its first sample (dotted),
    then over all events of the same duration, relative to its global mean,
    for crashes and flights. (b) The same with the geometric mean,
    $\exp\avg{\log(S_{ij}S_{ij}/\avg{S_{ij}S_{ij}})}$, which reflects the typical
    rather than the extreme strain. (c) The corresponding local Kolmogorov
    time, $\tau_{\eta,\rm local}/\taueta$, the geometric mean of (b) to the power
    $-1/2$. Shaded: sign flickers, events of one or two samples.}
    \label{fig:strain}
\end{figure}

Figure~\ref{fig:strain} tests this statistically. For each
event, we first compute a single number: the strain averaged over the samples
of that event. We then group the events by their duration, and average these
event means over all events of the same duration. Panel~(a) shows the result
as a function of duration, relative to the global mean $\avg{S_{ij}S_{ij}}$,
for crashes and for flights (solid curves). On this scale, a value of one
corresponds to surroundings of average activity. If long events occur where
the small scales are quiet, the curves should fall below one for long
durations.

The answer is clear. Apart from
the shortest events, discussed below, the strain first rises, peaking at
about $1.7$ times its global mean for events lasting 1--$2\,\taueta$, and then
falls steadily with duration: crashes of $5$, $10$ and $20\,\taueta$ see $0.93$,
$0.56$ and $0.32$ of the mean strain. Events of 1--$2\,\taueta$ thus occur in the
most active surroundings, whereas the longest events occur where the
strain is about three times weaker than on average. Long events live in
quiet regions.

Three further features of panel~(a) deserve attention.
The first concerns the moment at which the quiet surroundings appear. Does a
long event make its surroundings quiet, or does it begin in surroundings that
are already quiet? To answer this, the dotted curves show the strain at the
first recorded instant (sample) of each event. This value is recorded before anything
about the length of the event is decided. Yet the dotted curves decline with
duration in the same way as the solid ones: a long event begins in a region
that is already quiet. The low strain is therefore a condition in which a
long event starts, rather than a consequence of the event itself. In turn,
the local strain at the beginning of an event carries information about how
long the event will last.

The second concerns the shortest events, which break the trend. These events
span only one or two recorded instants, that is, less than about half a
Kolmogorov time (shaded), and are sign flickers. In them, a small $P$ changes
sign twice in quick succession: it crosses zero and, almost immediately,
crosses back. Such flickers occur where $P$ remains close to zero, and $P$ is
weak where the strain is weak. They therefore occur in quiet surroundings
despite their short duration, and are of a different nature from the flights
and crashes discussed above.

The third concerns the difference between crashes and flights. At equal
duration, flights experience $3$--$9\%$ more strain than crashes. This
difference is small, but it is meaningful. The strain is unchanged under time
reversal: reversing the velocity reverses the velocity gradients, and leaves
$S_{ij}S_{ij}$ unchanged. A crash played backwards is thus a flight of the
same duration and with the same mean strain. In a time-reversible flow, the
crash and flight curves of panel~(a) would therefore coincide. Their
difference is a further trace of the irreversibility found in
Sec.~\ref{sec:arrow}.

Panel~(a) uses the arithmetic mean. Since the strain fluctuates over orders of
magnitude, this mean is dominated by occasional intense bursts. The typical
strain is better described by the geometric mean,
$\exp\avg{\log(S_{ij}S_{ij}/\avg{S_{ij}S_{ij}})}$, shown in panel~(b). It
follows the same trend, falling to $0.27$ for events of $20\,\taueta$.

It is useful to translate this result into a timescale [panel~(c)]. The small
scales of a turbulent flow evolve on the Kolmogorov time, and locally on the
local Kolmogorov time,
\begin{equation}
\tau_{\eta,\rm local}=\Big(\frac{\nu}{\epsilon}\Big)^{1/2}\propto(S_{ij}S_{ij})^{-1/2},
\label{eq:localtau}
\end{equation}
so that $\tau_{\eta,\rm local}/\taueta=(S_{ij}S_{ij}/\avg{S_{ij}S_{ij}})^{-1/2}$.
Evaluated with the geometric mean, this local time is close to $\taueta$ for
events of about $2\,\taueta$, and grows steadily with duration, reaching about
$1.9\,\taueta$ for events of $20\,\taueta$. During the longest events, the
small-scale motion around the particle thus runs about twice as slowly as on
average. Measured in local Kolmogorov times, a crash of $20\,\taueta$ lasts
only about ten.

\subsection{The local strain paces the acceleration}
If the local strain sets the pace of the small scales, it should also set the
pace of the acceleration, whose orientation relative to the velocity decides
the sign of $P$. Since the tracer accelerations were not stored, we obtain
the acceleration from them by central differences,
$\mathbf{a}_k=(\mathbf{u}_{k+1}-\mathbf{u}_{k-1})/2\Delta t$, over an interval
$2\Delta t\approx0.4\,\taueta$. This acts as a mild low-pass filter: it
slightly underestimates the acceleration variance, but leaves timescales of
order $\taueta$ and longer, as well as ratios of conditional statistics,
reliable.

\begin{figure*}
    \centering
    \includegraphics[width=1.0\linewidth]{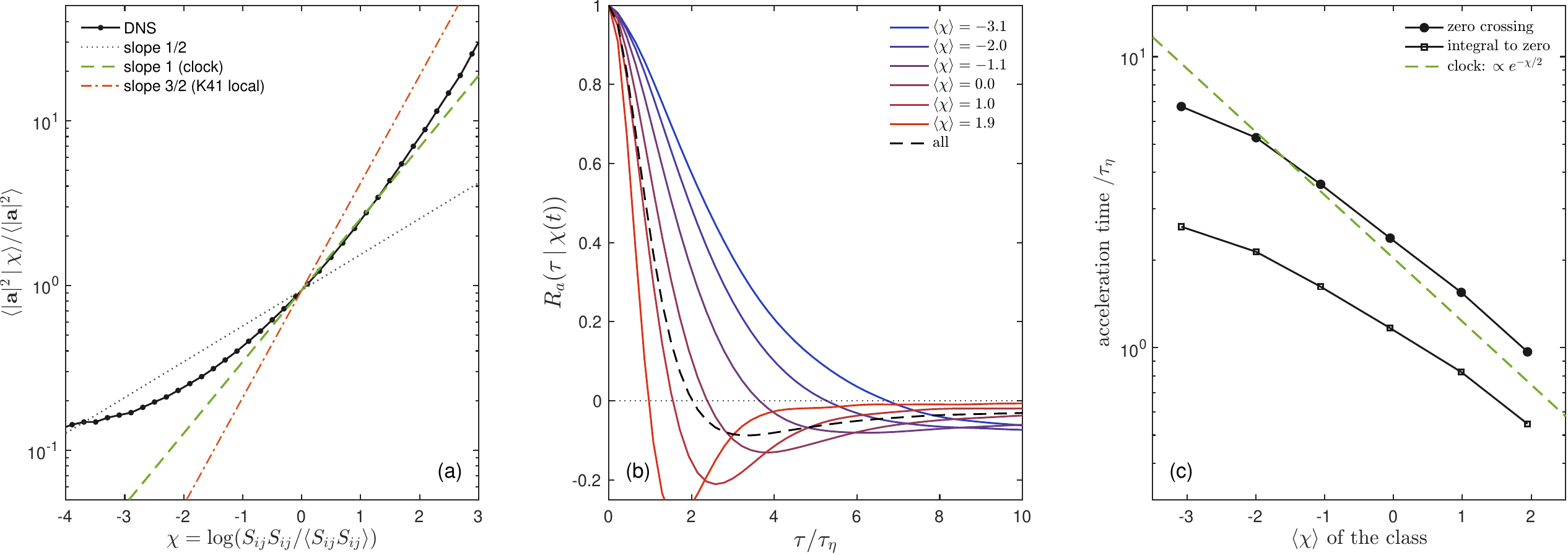}
    \caption{Acceleration statistics conditioned on the local strain $\chi$. (a)
    Mean of $|\mathbf{a}|^2$ conditioned on $\chi$, relative to its global mean,
    with reference slopes $1/2$, $1$ (the dimensional estimate used by the
    clock model introduced below) and $3/2$ (local Kolmogorov scaling). (b) Autocorrelation of $\mathbf{a}$ conditioned on $\chi$ at the
    start of the lag, six classes from low (blue) to high (red) strain, and
    unconditional (dashed). (c) Zero crossing (circles) and integral time
    (squares) of the conditional autocorrelations, against the mean $\chi$ of
    each class; dashed: $e^{-\chi/2}$, the dimensional estimate, assumed by
    the clock model introduced below.}
    \label{fig:accelstrain}
\end{figure*}

We measure the local strain by its logarithm relative to the mean,
$\chi=\log(S_{ij}S_{ij}/\avg{S_{ij}S_{ij}})$ [Eq.~(\ref{eq:chi})], taken at
the same recorded instant as the acceleration. Negative values of $\chi$
correspond to regions quieter than average, and positive values to regions
more active than average. Figure~\ref{fig:accelstrain} relates the
acceleration to $\chi$. Panels~(b) and~(c) show the autocorrelation of
$\mathbf{a}$ conditioned on the value of $\chi$ at the start of the lag;
panel~(a) shows the mean of $|\mathbf{a}|^2$ conditioned on $\chi$. The
correlation time of the acceleration falls steadily with the local strain.
The zero crossing of its autocorrelation decreases from $6.7\,\taueta$ in the
quietest regions ($\avg{\chi}=-3.1$) to $1.0\,\taueta$ in the most active
($\avg{\chi}=1.9$), a factor of seven.

How does this compare with the local Kolmogorov time? Since
$\tau_{\eta,\rm local}\propto(S_{ij}S_{ij})^{-1/2}\propto e^{-\chi/2}$, the
logarithm of a correlation time set by $\tau_{\eta,\rm local}$ would have a
slope of $-1/2$ against $\chi$. The measured slope is $-0.39$ (zero crossing)
or $-0.31$ (integral time). Two effects flatten the measured dependence:
$\chi$ relaxes towards its mean during the lag, and the finite-difference
smoothing lengthens the shortest correlation times. The true slope therefore
lies between about $-0.4$ and $-0.5$. The local strain thus paces the
acceleration, as the picture of a local Kolmogorov time suggests, and with
nearly the dimensional exponent.

\subsection{From quiet regions to a local clock}
These observations form the basis of the next model. The acceleration, and
with it the sign of $P=\mathbf{u}\cdot\mathbf{a}$, is paced by the small
scales. A particle crossing a quiet region thus lives, in effect, on a slower
clock, and its events last longer. Three further properties of the local
strain make such a clock a natural description:

\begin{enumerate}
    \item The strain varies slowly. The autocorrelation of $\chi$ along
    trajectories is not a single exponential: a fast drop over a few Kolmogorov
    times is followed by a slower decay. Three estimates of a single correlation
    time, the integral time ($8.70\,\taueta$), the $1/e$ time ($6.56\,\taueta$)
    and the time of an exponential fit ($11.01\,\taueta$), are nevertheless all
    longer than a typical event. A particle therefore spends extended stretches
    in quiet or in active surroundings.
    \item Its fluctuations are close to
    log-normal~\cite{kolmogorov1962refinement,pope1990velocity}: $\chi$ is nearly
    Gaussian, with variance $\sigma_\chi^2=1.168$, skewness $-0.14$ and flatness
    $3.07$, and a slightly fat low-strain tail (Fig.~\ref{fig:chi} in
    Appendix~\ref{app:models}).
    \item The strain is essentially independent of the energy of the particle.
    One might suspect that low-energy particles sit in quiet regions; the DNS
    shows otherwise (Fig.~\ref{fig:energy} in Appendix~\ref{app:models}). The
    mean of $\chi$ conditioned on $E$ is flat from $E=0.003\avg{E}$ to $\avg{E}$,
    with a logarithmic slope of $0.003$, against $3/2$ for the dimensional
    estimate $\epsilon\propto E^{3/2}$. A coupling appears only at high energies,
    where states are rare, and the correlation between $\chi$ and $\log E$ is
    $0.064$. To a good approximation, the surroundings of a particle are thus
    independent of its speed.
\end{enumerate}

A fluctuating clock also offers a simple explanation for the heavy tails.
Since the clock varies slowly compared with an event, consider a stretch of
constant clock rate $r$. Within it, event durations follow the surrogate
distribution $p_G$, rescaled by $1/r$. Averaging over the distribution $f(r)$
of clock rates then gives
\begin{equation}
p(T)=\int p_G(rT)\,r\,f(r)\,\mathrm{d}r.
\label{eq:superposition}
\end{equation}
Each clock rate contributes a steep tail, but mixing these tails over a broad
distribution of rates produces one that decays much more slowly, since the
slowest clock rates dominate at large $T$. Long events thus come from
slow-clock stretches.

Is $f$ broad enough? Since $\chi$ is nearly Gaussian, a clock rate set by the
local Kolmogorov time, $r\propto e^{\chi/2}$, is nearly log-normal, and $f$ is
indeed broad. This is the mechanism of
superstatistics~\cite{beck2003superstatistics,reynolds2003superstatistical,beck2007statistics}
and of random time changes in multifractal Lagrangian
models~\cite{bacry2001multifractal,chevillard2003lagrangian,biferale2004multifractal,viggiano2020modelling}; here, every
ingredient is calibrated on the DNS.

\subsection{The clock model}
We therefore run the Gaussian surrogate on a local clock. The model has two
ingredients: a signal for the local strain along each trajectory, and a clock
driven by it.

For the strain, we take $\chi(t)$ along each trajectory to be an
Ornstein--Uhlenbeck process, independent of the velocity, as assumed for the
dissipation in the model of Ref.~\cite{pope1990velocity}:
\begin{equation}
\mathrm{d}\chi=-\frac{\chi-\mu}{T_\chi}\,\mathrm{d}t
+\sqrt{\frac{2\sigma_\chi^2}{T_\chi}}\,\mathrm{d}W,\qquad
\mu=-\frac{\sigma_\chi^2}{2}.
\label{eq:ou}
\end{equation}
Its stationary distribution is Gaussian, with mean $\mu$ and variance
$\sigma_\chi^2$, so that $\avg{e^\chi}=e^{\mu+\sigma_\chi^2/2}=1$; $e^\chi$
thus plays the role of $S_{ij}S_{ij}/\avg{S_{ij}S_{ij}}$.

The clock runs at the local Kolmogorov rate, set by $\chi$ and normalised to
unit mean,
\begin{equation}
r(t)=\frac{e^{\chi/2}}{\avg{e^{\chi/2}}}=e^{\chi/2+\sigma_\chi^2/8}.
\label{eq:rate}
\end{equation}

Let $\mathbf{G}(s)$ denote a realisation of the Gaussian surrogate of
Sec.~\ref{subsec:surrogate}, as a function of its own time $s$. In the
surrogate alone, the velocity is $\mathbf{u}(t)=\mathbf{G}(t)$; in the clock
model, $\mathbf{G}$ is instead read out at an internal time $\phi(t)$, which
advances at the local rate $r$:
\begin{equation}
\phi(t)=\int_0^t r(t')\,\mathrm{d}t',\qquad \mathbf{u}(t)=\mathbf{G}\big(\phi(t)\big).
\label{eq:clockmodel}
\end{equation}

What does the clock do to the velocity? Where $r<1$, the surrogate plays in
slow motion. The velocity takes the same values as in the surrogate, so its
one-point statistics, and those of $E$, are unchanged. All timing, however, is
stretched by $1/r$, and since $\mathbf{a}=r\,\mathrm{d}\mathbf{G}/\mathrm{d}\phi$,
the acceleration and the power are scaled by $r$. Where $r>1$, the surrogate
correspondingly plays faster.

Three properties keep the comparison with the surrogate clean: 
\begin{enumerate}
\item With
$\sigma_\chi=0$ the clock runs at the constant rate $r=1$, and the model
reduces exactly to the surrogate; the clock is the only new ingredient.
\item Since $\avg{r}=1$, internal and physical time advance together on
average, and the velocity autocorrelation changes by at most a few percent
(Fig.~\ref{fig:RuModels}). 
\item $\mathbf{G}$ and $\chi$ are stationary,
time-reversible and independent, so the model, like the surrogate, is
time-reversible.
\end{enumerate}

The DNS supports the timing of this model, but only partly the corresponding
scaling of its amplitude. In the model, $\mathbf{a}\propto r$, so the mean of
$|\mathbf{a}|^2$ grows as $e^\chi$, with a logarithmic slope of one against
$\chi$. In the DNS, the mean of $|\mathbf{a}|^2$ conditioned on $\chi$ also
grows with $\chi$, but not as a single power [Fig.~\ref{fig:accelstrain}(a)].
Its logarithmic slope is about $0.5$ in quiet regions, levelling off at
$12$--$17\%$ of the mean in the quietest; $0.88$ for $-1<\chi<1$; and
$1.2$--$1.5$ at the highest strains, approaching local Kolmogorov scaling,
$a\sim\epsilon^{3/4}\nu^{-1/4}$~\cite{vedula1999similarity,yeung2006acceleration}.

The model, moreover, counts the strain dependence twice. Its Gaussian
acceleration $\mathbf{G}'$ already carries the full DNS variance, which
includes the contributions of all strain levels; multiplying it by $r$ adds
the strain dependence again. Since $r$ and $\mathbf{G}$ are independent,
$\avg{a^2}=\avg{r^2}\avg{G'^2}$, with $\avg{r^2}=e^{\sigma_\chi^2/4}=1.34$, and
the acceleration variance of the model is $34\%$ too large
(Table~\ref{tab:comparison}). This defect, however, leaves every persistence
statistic unaffected. Since $P=r\,\mathrm{d}E_G/\mathrm{d}\phi$ with $r>0$, the
sign of $P$ depends only on the timing, which is precisely the part of the
model the DNS supports.

Two statements should therefore be kept apart. The DNS \emph{observations}
are that long events occur where the local strain is low
(Fig.~\ref{fig:strain}), and that the local strain sets the correlation time
of the acceleration (Fig.~\ref{fig:accelstrain}). The random time change of
Eq.~(\ref{eq:clockmodel}) is a \emph{modelling assumption} built on these
observations: a kinematic reparametrisation of time, which lets a single
measured quantity pace the whole velocity signal. It is a kinematic
description, rather than a dynamical law derived from the Navier--Stokes
equations. Its justification is that, with parameters taken from the DNS, it
accounts for most of the persistence statistics, as we show below, and that
its failures are informative.

All parameters come from the DNS. The surrogate $\mathbf{G}$ uses the
measured $R_u$; the strain signal uses the measured variance,
$\sigma_\chi^2=1.168$, and $T_\chi=8.70\,\taueta$, the integral time of
$R_\chi$. Since $R_\chi$ is not exponential, we also use the two bracketing
values, $6.56$ and $11.01\,\taueta$, to test the sensitivity of the results.
The exponent $1/2$ in Eq.~(\ref{eq:rate}) is the dimensional one of
Eq.~(\ref{eq:localtau}), consistent with the measured dependence of the
acceleration correlation time on the strain [Fig.~\ref{fig:accelstrain}(c)].
No parameter is adjusted to persistence data. Details of the construction are
given in Appendix~\ref{app:models}.

\begin{figure*}
    \centering
    \includegraphics[width=1.0\linewidth]{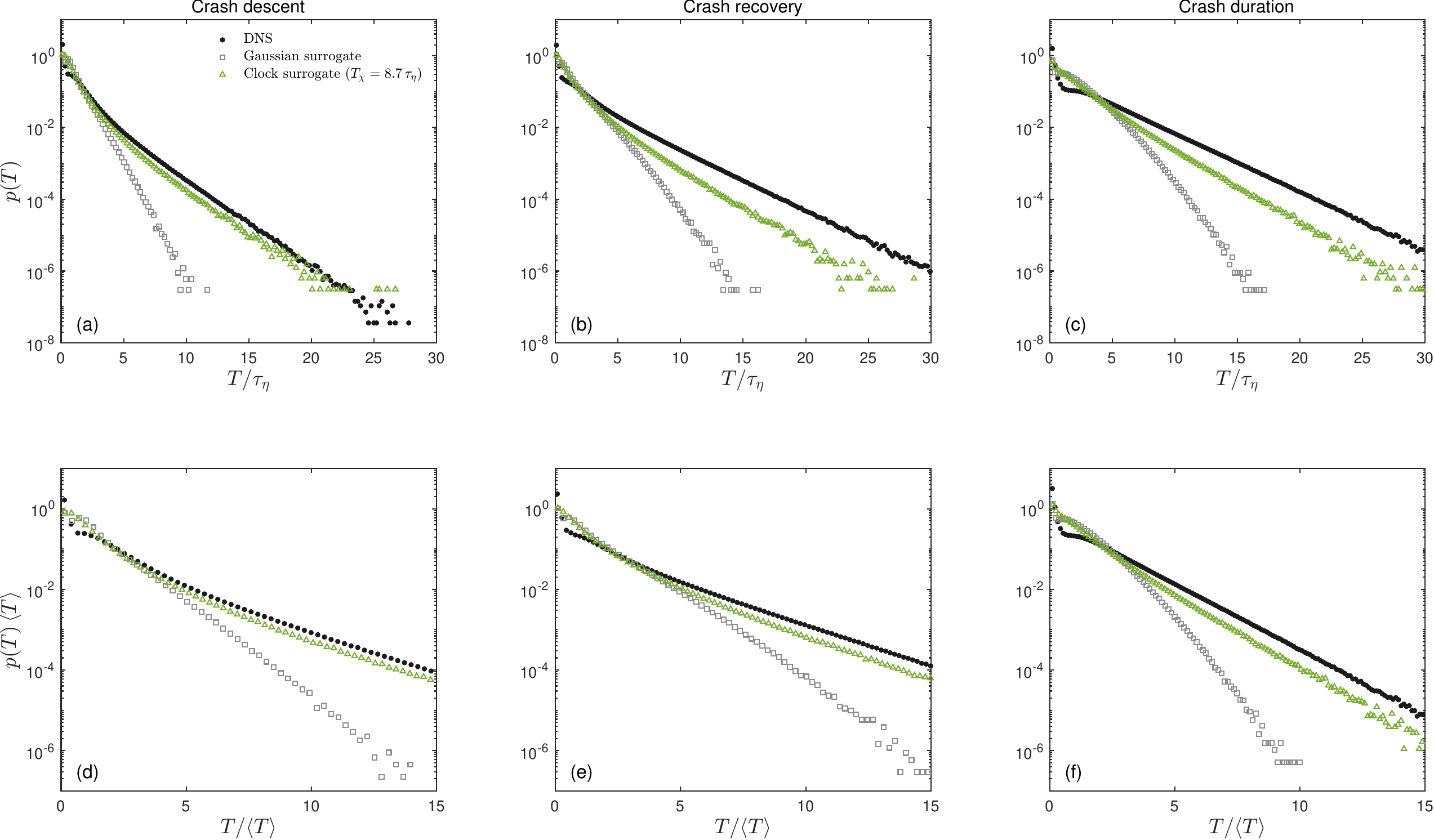}
    \caption{Crash persistence in the DNS, in the Gaussian surrogate, and in
    the clock model ($T_\chi=8.70\,\taueta$; no parameter fitted to persistence
    data). (a)--(c) PDFs of descent, recovery and duration. (d)--(f): the
    same, rescaled by their means.}
    \label{fig:clock}
\end{figure*}

\subsection{What the clock achieves}
How much does the clock change? Figure~\ref{fig:clock} shows that it
transforms the persistence statistics. The tail rates become
$\Lambda\taueta=0.642$, $0.548$ and $0.508$ for descent, recovery and
duration, against $0.604$, $0.419$ and $0.377$ in the DNS, and $1.50$, $0.98$
and $0.89$ for the surrogate. The descent PDF, in particular, follows the DNS
over six decades, up to about $25\,\taueta$.

The improvement is largest for the longest events. Table~\ref{tab:gap} lists
the share of the gap between surrogate and DNS that the clock closes, that
is, the fraction of the difference in tail rate that it removes. This share
grows with the length of the events: from $90$ to $99\%$ for the descent,
$63$ to $86\%$ for the recovery, and $52$ to $84\%$ for the duration. Crashes
longer than $10\,\taueta$ now make up $0.49\%$ of all crashes, against
$0.03\%$ for the surrogate and $1.8\%$ in the DNS; beyond $15\,\taueta$, they
are $450$ times more frequent than for the surrogate.

The clock changes the shape of the distributions, and not merely their
timescale. Rescaled by their means [Fig.~\ref{fig:clock}(d)--(f)], the PDFs
of the clock model lie close to those of the DNS. The means themselves, on
the other hand, barely move from those of the surrogate: $0.78$, $1.00$ and
$1.77\,\taueta$, against $0.75$, $0.97$ and $1.72\,\taueta$. This is expected
for $\avg{r}=1$. The clock redistributes event durations, lengthening some and
shortening others, rather than lengthening them all.

\begin{table}
\caption{Share of the gap between the Gaussian surrogate and the DNS
closed by the clock model,
$(\Lambda_{\rm surrogate}-\Lambda_{\rm clock})/(\Lambda_{\rm surrogate}-\Lambda_{\rm DNS})$,
for the three fit windows.}
\label{tab:gap}
\begin{ruledtabular}
\begin{tabular}{cccc}
window ($\taueta$) & descent & recovery & duration\\
\hline
$3$--$9$   & 90\% & 63\% & 52\%\\
$5$--$15$  & 96\% & 77\% & 74\%\\
$8$--$24$  & 99\% & 86\% & 84\%\\
\end{tabular}
\end{ruledtabular}
\end{table}

Beyond the tails, the clock also restores much of the coupling between the two
phases of an event. The reason is simple: one slow stretch of local time
lengthens both phases of the same crash (Fig.~\ref{fig:modelcoupling} in
Appendix~\ref{app:clocktests}). For crashes longer than $5\,\taueta$, the
correlation in excess of that of independent phases is $0.198$, against
$0.316$ in the DNS and $0.071$ for the surrogate; the clock thus recovers
about $60\%$ of the DNS coupling. Moreover, like the DNS and unlike the
surrogate, the model gives a mean descent preceding a recovery that keeps
growing with the recovery.

Two further checks are given in Appendix~\ref{app:clocktests}. The first
tests the mechanism itself. Does the model make its long events in quiet
regions, as the DNS does? Since the clock model provides its own strain,
$e^\chi$, the diagnostic of Fig.~\ref{fig:strain} can be applied to it
(Fig.~\ref{fig:clockstrain}). The result reproduces the shape of the DNS
curve: a peak at short durations, a crossing of the mean, and a monotonic
decline. This shape is, however, compressed in duration by a factor of two
to three. The model needs much quieter regions to make a long event: at
$20\,\taueta$, its crashes experience $0.11$ of the mean strain, against
$0.32$ in the DNS. Correspondingly, its event counts exceed those of the DNS
below about $4\,\taueta$, and fall short above. The model thus makes long
events in the right way, but needs more extreme quiet to do so.

The second check concerns robustness. The one uncertain input of the model is
the correlation time of the clock, $T_\chi$. Across its three values, the
tail rates change by $\pm0.2\%$, $\pm2\%$ and $\pm4$--$6\%$ in the three
windows (Fig.~\ref{fig:tchi}), much less than the remaining differences from
the DNS. The results are therefore insensitive to this choice.

\begin{figure*}
    \centering
    \includegraphics[width=1.0\linewidth]{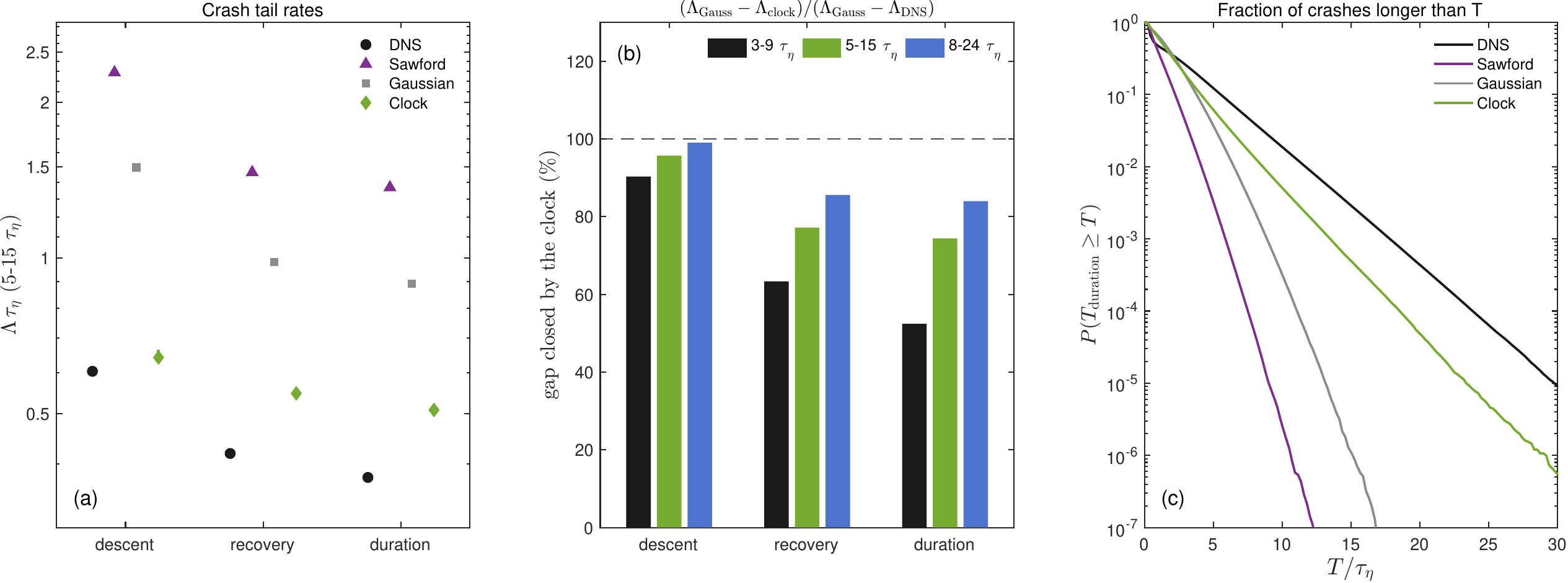}
    \caption{Crash persistence in the DNS and in the three models. (a) Crash tail rates in the reference
    window (bar: range over $T_\chi$). (b) Share of the gap between surrogate
    and DNS closed by the clock, for the three fit windows. (c) Fraction of
    crashes longer than $T$.}
    \label{fig:summary}
\end{figure*}

Figure~\ref{fig:summary} and Table~\ref{tab:comparison} summarise the three
models. Panel~(a) of the figure compares their tail rates with those of the
DNS, and panel~(b) shows the share of the gap between surrogate and DNS that
the clock closes. Panel~(c), the fraction of crashes longer than a given
time, shows most directly how far each model gets in producing long events.

Taken together, the models form a ladder, each adding one physical ingredient
to the previous one. The Sawford model reproduces the velocity correlation,
but with a rough acceleration. The Gaussian surrogate, with the measured
correlation, adds the smoothness of the acceleration, and with it accounts
for the kinematics, including the asymmetry between descent and recovery.
The clock, set by the measured fluctuations of the strain, adds a slowly
varying local pace, and accounts for most of the heavy tails and part of the
coupling between the phases.

\begin{table*}
\caption{The DNS and the three time-reversible models. Tail rates in the
reference window; ``excess correlation'': correlation of descent and
recovery in excess of that of independent phases, for crashes longer than
$5\,\taueta$.}
\label{tab:comparison}
\begin{ruledtabular}
\begin{tabular}{lcccc}
 & DNS & Sawford & Gaussian surrogate & clock model\\
\hline
$\avg{a^2}\taueta^2/\avg{u^2}$ & $0.060$ & $0.092$ & $0.060$ & $0.080$\\
crashes per particle & $129.7$ & $278.6$ & $155.0$ & $150.1$\\
mean duration ($\taueta$) & $2.00$ & $0.96$ & $1.72$ & $1.77$\\
$\Lambda_{\rm descent}/\Lambda_{\rm recovery}$ & $1.44$ & $1.56$ & $1.52$ & $1.17$\\
$\Lambda_{\rm descent}\,\taueta$ & $0.604$ & $2.286$ & $1.497$ & $0.642$\\
$\Lambda_{\rm recovery}\,\taueta$ & $0.419$ & $1.465$ & $0.983$ & $0.548$\\
$\Lambda_{\rm duration}\,\taueta$ & $0.377$ & $1.370$ & $0.892$ & $0.508$\\
fraction of crashes longer than $10\,\taueta$ & $1.8\%$ & $2\times10^{-6}$ & $0.03\%$ & $0.49\%$\\
excess correlation & $0.316$ & $0.027$ & $0.071$ & $0.198$\\
mean recovery after a long descent ($\taueta$) & $3.55$ & $1.32$ & $1.82$ & $2.33$\\
crash--flight difference & $2$--$9\%$ & $0$ & $0$ & $0$\\
\end{tabular}
\end{ruledtabular}
\end{table*}

The clock leaves three discrepancies. Recovery and duration tails remain
23--54\% too fast in every window, far outside the range spanned by $T_\chi$;
after a long descent, DNS recoveries last $3.55\,\taueta$ on average, those of
the model $2.33\,\taueta$. Since a time change stretches both phases of an event
alike, the descent/recovery ratio drops to $1.17$. And, as for any
reversible model, the irreversibility is absent.

\section{What the clock misses: the end of long crashes}
\label{sec:remains}
The clock model accounts for most of the long events; the way these events
end, however, differs from the DNS: recoveries after a long descent are too
short, and the tails of recovery and duration too fast
(Sec.~\ref{sec:clock}). What happens
at the end of long crashes in the DNS that the clock model misses? To answer
this, we follow the speed and the acceleration of the particle through a
crash, obtaining the acceleration from the stored velocities by backward
differences.

To follow the speed and the acceleration through a crash, it is useful to
split the power into separate factors. The stored power,
Eq.~(\ref{eq:power}), admits an exact decomposition of this kind \cite{Crawford2005jointstatistics}. Since
$E_k-E_{k-1}=\tfrac12(\mathbf{u}_k+\mathbf{u}_{k-1})\cdot(\mathbf{u}_k-\mathbf{u}_{k-1})$,
\begin{equation}
P_k=\bar{\mathbf{u}}_k\cdot\bar{\mathbf{a}}_k=|\bar{\mathbf{u}}_k|\,|\bar{\mathbf{a}}_k|\cos\theta_k,
\label{eq:decomposition}
\end{equation}
where $\bar{\mathbf{u}}_k=\tfrac12(\mathbf{u}_k+\mathbf{u}_{k-1})$ and
$\bar{\mathbf{a}}_k=(\mathbf{u}_k-\mathbf{u}_{k-1})/\Delta t$ are the mean
velocity and the mean acceleration between two consecutive recorded instants.
The data reproduce this decomposition to the precision of the stored digits.
The power is thus the product of three factors: the speed $|\bar{\mathbf{u}}|$,
the magnitude of the acceleration $|\bar{\mathbf{a}}|$, and their alignment,
$\cos\theta$. Equivalently, $P/|\bar{\mathbf{u}}|=|\bar{\mathbf{a}}|\cos\theta$
is the tangential acceleration, the component of the acceleration along the
path, whose complement, the normal acceleration, sets the curvature of the
trajectory~\cite{braun2006geometry,xu2007curvature}.

We record these three factors around the minimum of $P$ in each crash,
grouping crashes by their descent time, and apply the same routine to the
clock model. Inside a crash, $\cos\theta<0$ by definition. A useful reference
is an acceleration with a random direction: in three dimensions, $\cos\theta$
is then uniformly distributed between $-1$ and $1$, and restricted to
$\cos\theta<0$ it has the mean $\avg{\cos\theta}=-1/2$. Values below $-1/2$
thus indicate an acceleration aligned against the velocity more strongly than
chance alone would produce.

\begin{figure*}
    \centering
    \includegraphics[width=1.0\linewidth]{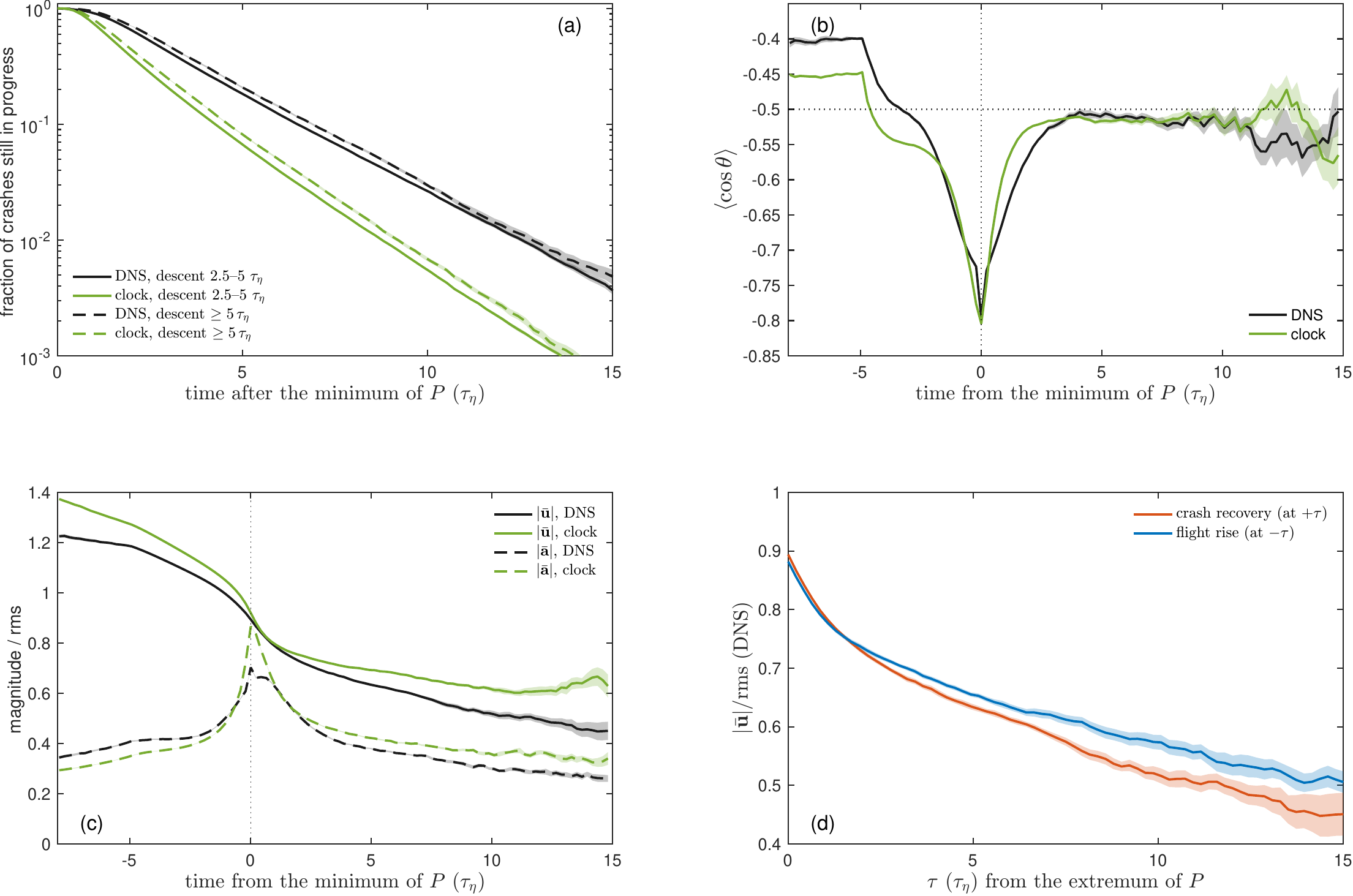}
    \caption{Crash statistics from the exact decomposition
    $P=|\bar{\mathbf{u}}||\bar{\mathbf{a}}|\cos\theta$, with all crashes
    aligned at the minimum of $P$ and $\tau$ measured from it.
        (a) Fraction of crashes still in progress a time
    $\tau$ after the minimum, for descents of $2.5$--$5\,\taueta$ (solid) and
    longer than $5\,\taueta$ (dashed): DNS (black) and clock model (green). (b)
    Mean alignment $\avg{\cos\theta}$ for descents longer than $5\,\taueta$;
    dotted: $-1/2$, the value for a randomly oriented acceleration. (c)
    Speed (solid) and acceleration (dashed), each normalised by its own
    root-mean-square value. (d) DNS: speed during crash recovery (at
    $+\tau$) and during the time-reversed flight rise (at $-\tau$). Bands:
    $\pm$ one standard error over ten groups of particles. All averages at a given $\tau$ are taken over crashes
    still in progress at that time [in (d), over flights still in progress],
    whose fraction is shown in (a).
}
    \label{fig:remains}
\end{figure*}

Consider first crashes with descents longer than $5\,\taueta$
(Fig.~\ref{fig:remains}). For these, the two phases look very different.

The descent is a gradual \emph{alignment}. As the energy loss accelerates,
the speed falls and the acceleration grows; above all, the acceleration turns
against the velocity, with $\avg{\cos\theta}$ going from $-0.40$ to $-0.80$
at the minimum of $P$.

The recovery, on the other hand, is the motion of a slow, weakly forced
particle. Both the speed and the acceleration decay, to $0.52$ and $0.30$ of
their root-mean-square values $10\,\taueta$ after the minimum, while
$\avg{\cos\theta}$ relaxes to $-1/2$ and stays there. During the recovery,
$P$ thus remains small because the particle is slow and its acceleration
weak, rather than because of any special orientation. The crash ends when the
randomly oriented, slowly varying acceleration happens to cross to the other
side, so that $\cos\theta$ changes sign.

Where does the clock model differ? Applying the same routine to the model
locates the deficit (Fig.~\ref{fig:remains}; standard errors from ten groups
of particles). Three differences stand out: 

\begin{enumerate}
    \item DNS crashes last longer:
    two Kolmogorov times after the minimum, $0.720\pm0.003$ of them are still in
    progress, against $0.459\pm0.002$ in the model. 
    \item The DNS acceleration
    stays aligned against the velocity for longer. The excess alignment, the
    amount by which $\avg{\cos\theta}$ lies below $-1/2$, is $0.138\pm0.003$ in
    the DNS against $0.074\pm0.001$ in the model one Kolmogorov time after the
    minimum, and $0.068\pm0.003$ against $0.028\pm0.001$ after two; from about
    three Kolmogorov times on, both are at the value of a randomly oriented
    acceleration. 
    \item DNS particles are slower: among crashes still in
    progress after $10\,\taueta$, they move at $0.52$ of the root-mean-square
    speed, against $0.61$ in the model. In the DNS, the deceleration thus stays
    aligned against the velocity for about one to two Kolmogorov times longer after the
    point of fastest loss, and slows the particle more than in the model.
\end{enumerate}

We refer to this behaviour as persistent braking. It differs from the
persistent accelerations of Ref.~\cite{bentkamp2019persistent}, which
measure the acceleration magnitude coarse-grained over a viscous time; here,
the persistence concerns the alignment of the deceleration with the
velocity at the end of long crashes.

These differences are robust (Appendix~\ref{app:braking}). They persist, with
significance between $5$ and $200$ standard errors, when the acceleration is
obtained by central instead of backward differences, when the data are
coarsened by a factor of two, and for the longest plausible memory of the
clock, $T_\chi=11.0\,\taueta$, which is the most favourable case for the
model. As in Sec.~\ref{sec:arrow}, these standard errors describe a single
flow realisation.

Why can a Gaussian model, even one running on a local clock,
not produce such persistent braking? In a stationary Gaussian model, the
velocity and the acceleration at the same instant are statistically
independent; on a clock, this holds at every clock rate. In such a model, the
acceleration is aligned against the velocity at the minimum of $P$ only
because we selected crashes there. After this instant, nothing keeps the
alignment, and it decays as fast as the acceleration decorrelates. In
turbulence, by contrast, the velocity and the acceleration are not
independent: the statistics of the acceleration depend on the velocity on
which it
acts~\cite{sawford2003acceleration,Mordant2004acceleration,Crawford2005jointstatistics}.
The alignment in the DNS lasts longer than the decorrelation of the
acceleration alone would allow, which points to a non-Gaussian coupling of
this kind.

Since our data do not include the pressure, the physical
origin of this coupling remains open. The acceleration of a fluid particle is,
however, dominated by the pressure
gradient~\cite{laporta2001fluid,vedula1999similarity,tsinober2001random}.
Deceleration by an adverse pressure gradient, as near a stagnation
point~\cite{davila2003richardson,goto2005acceleration}, is therefore a natural
hypothesis, which remains to be tested.

The same phase also shows a time asymmetry. Under time reversal, crash
recoveries correspond to flight rises. The two agree in the magnitude and the
orientation of the acceleration, but beyond about $4\,\taueta$, flights rise
at somewhat higher speeds than crashes recover [Fig.~\ref{fig:remains}(d)].
This difference amounts to three to seven group standard errors; once the
variability between realisations is taken into account, it is therefore
suggestive rather than conclusive.

\section{Conclusions}
\label{sec:conclusions}

The kinetic energy of a fluid particle in turbulence rises and falls in an
irregular sequence of flights and crashes. The most striking feature of this
sequence is that a crash reaches its point of fastest energy loss quickly and
then recovers slowly, which invites an interpretation in terms of the arrow
of time. Our results, obtained from $10^6$ tracers in a direct numerical
simulation at $Re_\lambda\approx220$, suggest a more nuanced picture. The
asymmetry within a crash is compatible with time reversibility: played
backwards, a crash becomes a flight, and the asymmetry is reproduced by a
Gaussian process with the measured velocity autocorrelation, in which time
has no preferred direction. It reflects instead the simple fact that a crash
ends at a minimum of the kinetic energy, where the particle is slow and the
power lingers close to zero. A genuine irreversibility appears when crashes
are compared with flights played backwards, as time-reversal symmetry
requires. It is weak, with tail rates differing by $2$--$9\%$, and it is
concentrated near those same minima.

Much of the temporal organisation of energy exchange can thus be understood
without an arrow of time, provided two ingredients are respected. The first
is the smoothness of the acceleration. The classic Sawford model matches the
velocity autocorrelation but has a rough acceleration and, as Rice's formula
explains, changes the sign of the power far too often; a process with the
measured, smooth acceleration changes it at nearly the right rate. The second
is the intermittency of the small scales. Long events, far more frequent in
the simulation than in any Gaussian process with the measured correlations,
occur where the local strain is weak and the acceleration decorrelates
slowly. A velocity read out on a local clock, set by the measured
fluctuations of the strain, reproduces most of them without any adjustable
parameter. In this picture, most of the heavy persistence tails are an
imprint of the slow, nearly log-normal fluctuations of the small-scale
activity on the timing of energy exchange.

The one feature this description misses is the end of long crashes. There,
the deceleration of a particle remains aligned against its velocity for
longer than in the models we have tested, and slows the particle more, so that the recovery lasts longer than in the model. The same phase is
where the timing is most clearly irreversible. That these two features
coincide suggests that the arrow of time in Lagrangian energy exchange is
tied to the way particles are slowed down near minima of their energy. The
mechanism, however, remains to be established. Braking by an adverse
pressure gradient near a stagnation-point-like region ~\cite{davila2003richardson,goto2005acceleration} is a natural
hypothesis, which remains to be tested, since the pressure was not stored.

Some limitations qualify these conclusions. All results come from a single
flow realisation at one Reynolds number, and our error bars describe the
variability within it. Absolute tail rates also depend on the sampling
interval, which is why every comparison is made at the same interval. These
limitations point to several natural extensions. The clock model, whose
inputs (the velocity autocorrelation and the statistics of the strain) carry
the dependence on the Reynolds number, makes definite predictions for how the
persistence statistics change with $Re_\lambda$, which remain to be tested. A
model that also captures the end of long crashes will need a persistent
braking that preserves the measured velocity autocorrelation and the
stationary statistics of the energy, for instance within a nonlinear Markov
model for $(\mathbf{u},\mathbf{a})$ whose stationary distribution is fixed by
construction. Such a term is necessarily non-Gaussian and, since it acts
after decelerations, possibly time-asymmetric; it may therefore account for
part of the irreversibility as well, and the profiles of
Fig.~\ref{fig:remains} provide its test. On the side of the simulations,
storing the tracer acceleration together with its pressure and viscous
contributions, and repeating the analysis in independent realisations and at
other Reynolds numbers, would test the braking hypothesis and the generality
of these results directly.

\begin{acknowledgments} 
We thank Anupam Kundu for several discussions on the use of stochastic models in this 
problem.
S.S.R. acknowledges the Indo-French Centre for the Promotion of Advanced
	Scientific Research (IFCPAR/CEFIPRA, Project No. 6704-1) for support.
	This research was supported in part by the International Centre for
	Theoretical Sciences (ICTS) for the program --- 11th Indian Statistical
	Physics Community Meeting (code: ICTS/11thISPCM2026/04).  The
	simulations were performed on the ICTS clusters Mario, Tetris, and
	Contra. M.J.P. and S.S.R. acknowledge the support of the DAE,
	Government of India, under Projects No. RTI4019 and No. RTI4013.
        During the preparation of this manuscript, Claude Opus 5.5 (Anthropic) was
used to assist in writing the MATLAB codes for the stochastic models, to
improve the visual presentation of the figures, and to assist with language
editing. The authors reviewed and verified all outputs, and take full
responsibility for the content of the manuscript.	
\end{acknowledgments}

\appendix

\section{Statistical robustness of the irreversibility}
\label{app:robust}

\begin{figure*}
    \centering
    \includegraphics[width=1.0\linewidth]{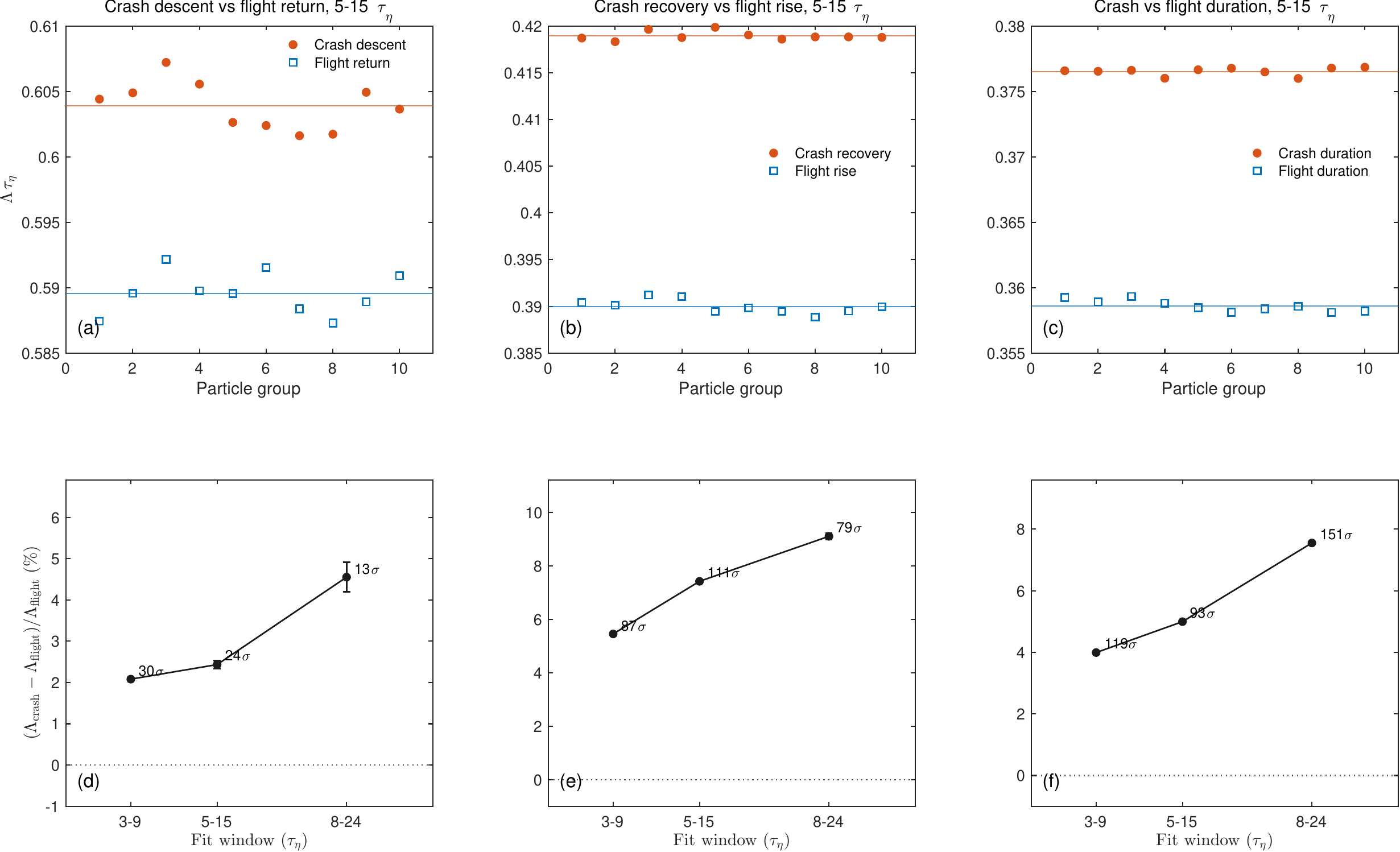}
    \caption{Statistical robustness of the crash--flight difference. Top:
    tail rates in the reference window for ten groups of $10^5$ particles,
    crash phase (filled) and its time-reversed flight counterpart (open);
    lines: group means. Bottom: paired relative difference, mean and
    standard error over the groups, for the three fit windows, with its
    significance.}
    \label{fig:groups}
\end{figure*}

The tail rates of crash phases exceed those of their time-reversed
counterparts in flights by 2--9\% (Sec.~\ref{sec:arrow},
Table~\ref{tab:arrow}). Four checks establish that this difference is a
property of the flow and not of the analysis or of the data.

First, \emph{particle groups}. Splitting the tracers into ten groups of $10^5$
and fitting each group separately (Fig.~\ref{fig:groups}), the difference
is positive in every group, pair and window. Crash and flight rates of a
group come from the same particles, so common fluctuations cancel in the
paired difference, and its standard error is small (Table~\ref{tab:arrow}).

\begin{figure*}
    \centering
    \includegraphics[width=1.0\linewidth]{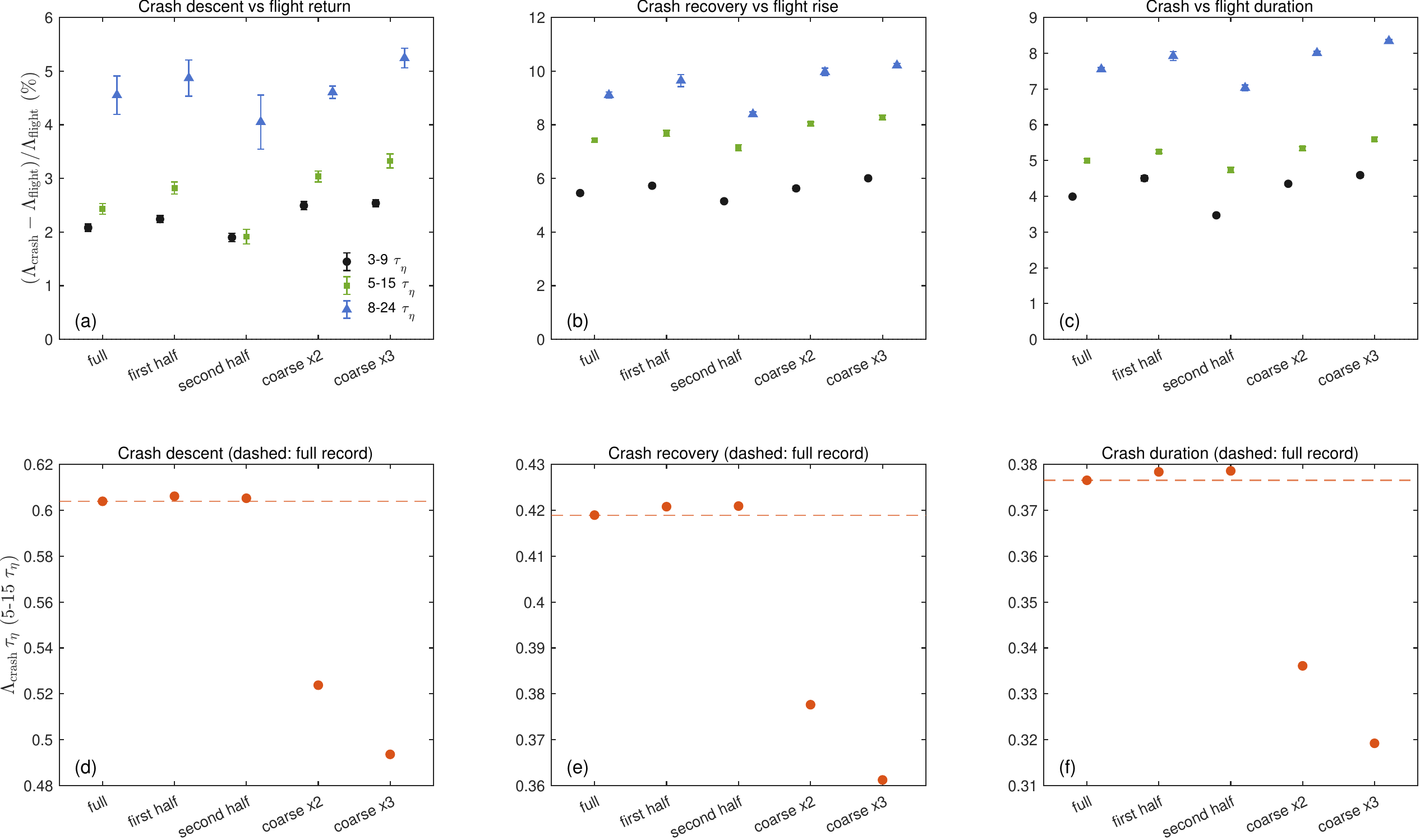}
    \caption{Robustness to the stretch of the record and to the sampling
    interval. Datasets: full record; its first and second halves
    (consecutive, $\approx268\,\taueta$ each); power averaged over 2 and 3
    samples (equivalent to sampling intervals of $0.43$ and $0.64\,\taueta$).
    Top: paired crash--flight difference, three fit windows. Bottom: crash
    tail rates in the reference window; dashed: full record.}
    \label{fig:robust}
\end{figure*}

Second, \emph{the two halves of the record}. The groups share one flow
realisation, so their scatter does not capture variations between
different stretches of the flow. Repeating the analysis on the two
halves of the record, about $268\,\taueta$ each (Fig.~\ref{fig:robust}), both
halves show the same pattern, and their tail rates agree to $0.4\%$; the
crash--flight differences, however, differ between the halves by five to
ten group standard errors (for instance $4.50\pm0.08\%$ and $3.47\pm0.06\%$
for the duration in the window $3$--$9\,\taueta$). Taking this spread as the
uncertainty, the irreversibility remains significant at about five standard
deviations for the pair descent/return, the weakest, and about eight or more for recovery/rise and duration (half the difference between the halves, about $0.5\%$, against a mean of $3.99\%$ in the example above). Both kinds of error bars describe a single
flow realisation: neither ten groups of particles nor two consecutive
halves of one record, each about thirteen Lagrangian integral times long,
are independent turbulent flows. Variations between realisations, and the
dependence on the forcing and on the Reynolds number, are not covered by
our uncertainty estimates.

Third, \emph{the sampling interval}. Averaging $k$ consecutive values of $P$
gives exactly the backward difference of $E$ over $k\Delta t$, i.e.\ the data
as if stored $k$ times less often. For $k=2$ and $3$ the irreversibility
keeps its sign and pattern, and grows slightly (recovery/rise in the
reference window: $7.4$, $8.0$ and $8.3\%$). The tail rates themselves,
however, decrease, by $11$ and $15\%$ for the duration: coarser sampling
merges short sign changes that otherwise split long events
(Sec.~\ref{sec:arrow}).

\begin{figure*}
    \centering
    \includegraphics[width=1.0\linewidth]{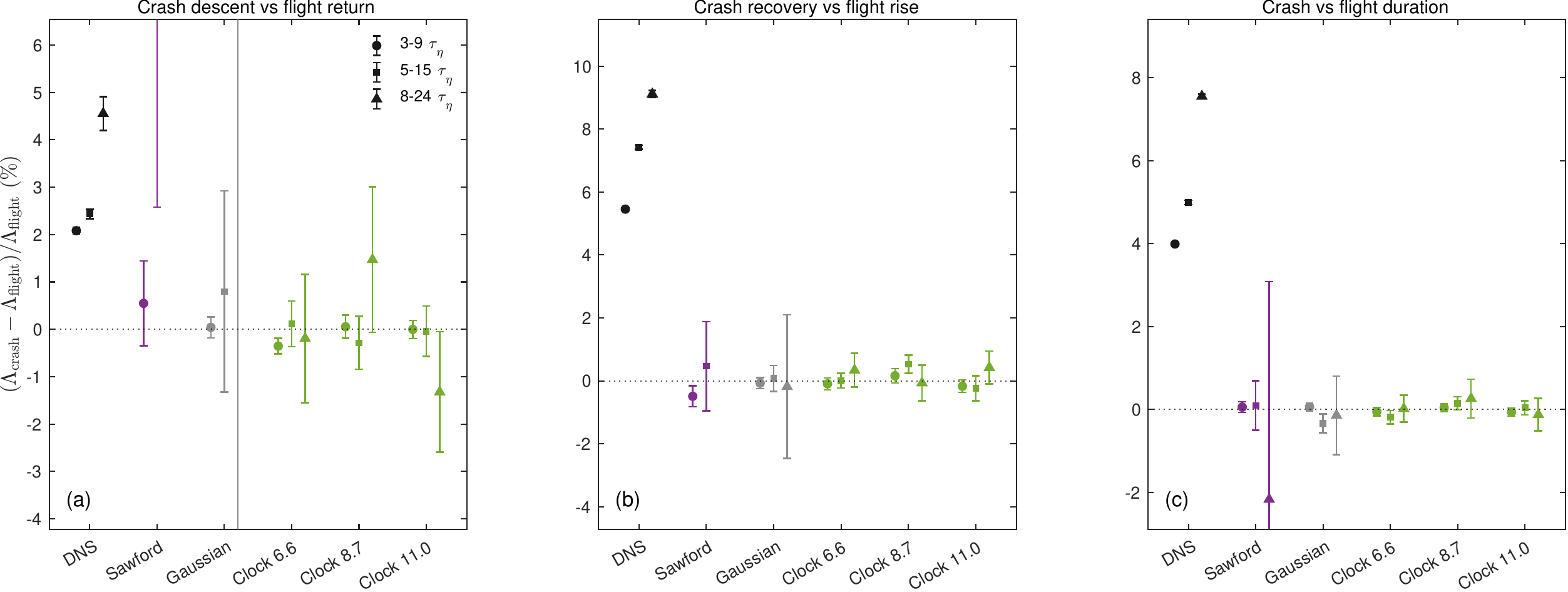}
    \caption{Time-reversal test for the DNS and every model: relative
    difference of the tail rates of crash phases and of their time-reversed
    counterparts in flights, mean and standard error over ten groups of
    particles, for the three fit windows. ``Clock'' labels give $T_\chi$ in
    units of $\taueta$. Points with large errors, for windows containing few
    events, extend beyond the axes; the Sawford descent has
    too few events to be fitted in the window $8$--$24\,\taueta$.}
    \label{fig:reversibility}
\end{figure*}

Fourth, \emph{time-reversible models}. The event convention
is exactly symmetric under time reversal (Sec.~\ref{sec:dns}), so the
analysis itself cannot create the effect. As a direct check, we apply the
test of Fig.~\ref{fig:groups} to every model of Secs.~\ref{sec:kinematics}
and~\ref{sec:clock} (Fig.~\ref{fig:reversibility}). All of them are
time-reversible, so their crash--flight differences must vanish. All 44
model values that can be fitted (the Sawford descent in the window
$8$--$24\,\taueta$ has too few events) are consistent with zero, with one
value at $2.1$ standard errors, as expected by chance, whereas the DNS
differs from zero by many standard errors in every case. The analysis
introduces no spurious irreversibility, for rough, smooth or
clock-modulated signals alike.

\section{Inputs and construction of the models}
\label{app:models}

\begin{figure*}
    \centering
    \includegraphics[width=1.0\linewidth]{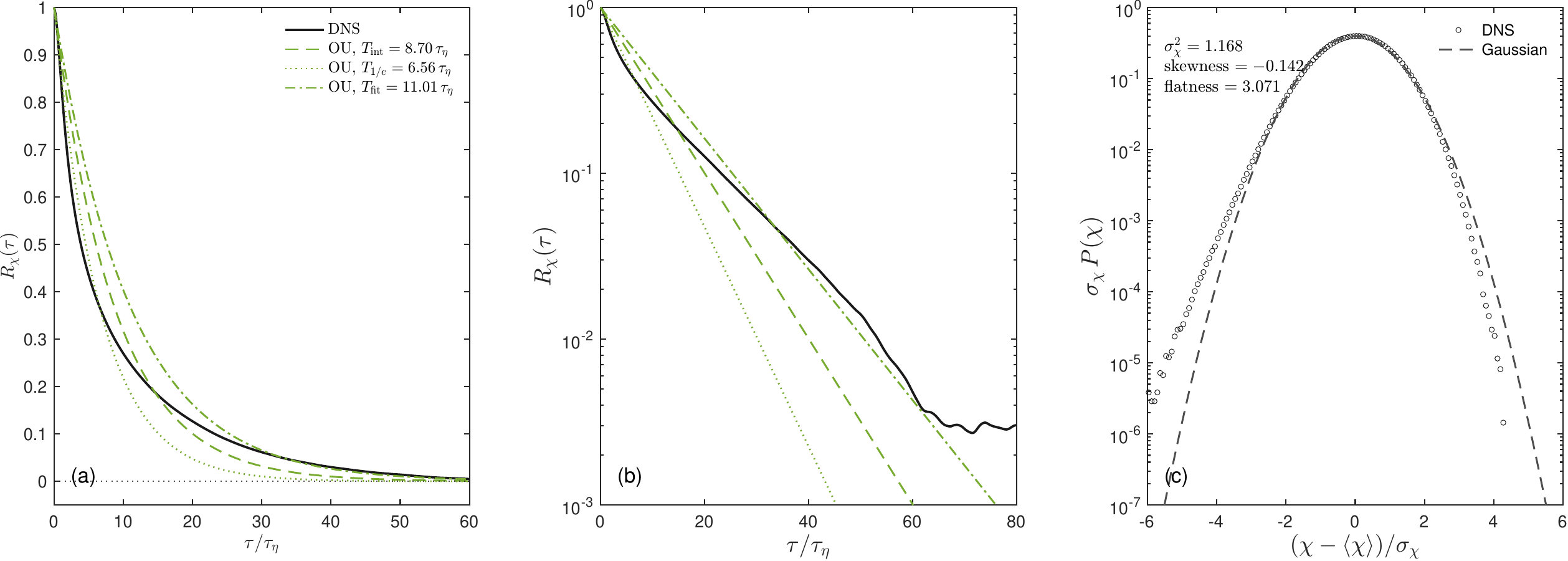}
    \caption{The local strain along trajectories,
    $\chi=\log(S_{ij}S_{ij}/\avg{S_{ij}S_{ij}})$. (a) Autocorrelation
    $R_\chi$, with three single-exponential approximations (integral time,
    $1/e$ time, and fit). (b) The same on a logarithmic axis. (c) PDF of the
    standardised $\chi$, against a Gaussian.}
    \label{fig:chi}
\end{figure*}

\begin{figure*}
    \centering
    \includegraphics[width=1.0\linewidth]{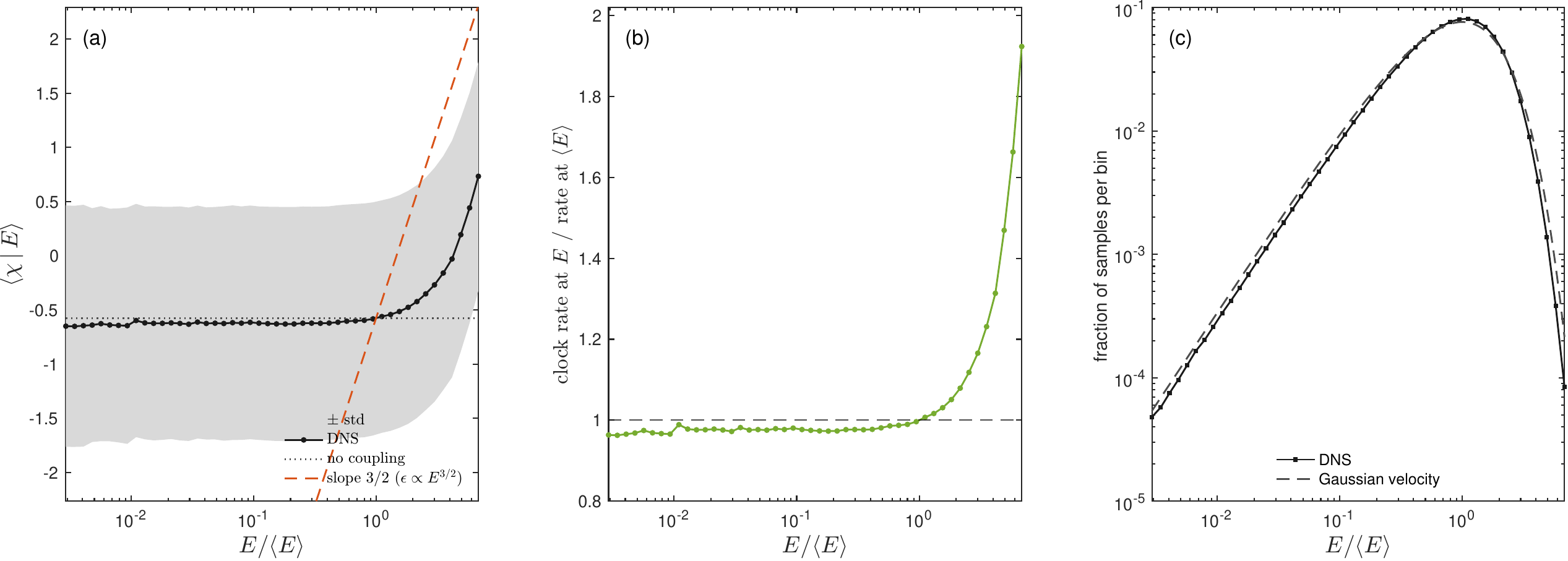}
    \caption{Local strain and kinetic energy. (a) Mean of $\chi$ conditioned
    on $E$ (shaded: one standard deviation), with the no-coupling line and
    the slope $3/2$ of the dimensional estimate $\epsilon\propto E^{3/2}$. (b)
    Implied local clock rate at energy $E$, relative to its value at
    $E=\avg{E}$. (c) Distribution of $E/\avg{E}$ and the prediction for
    Gaussian velocities.}
    \label{fig:energy}
\end{figure*}

\begin{figure*}
    \centering
    \includegraphics[width=1.0\linewidth]{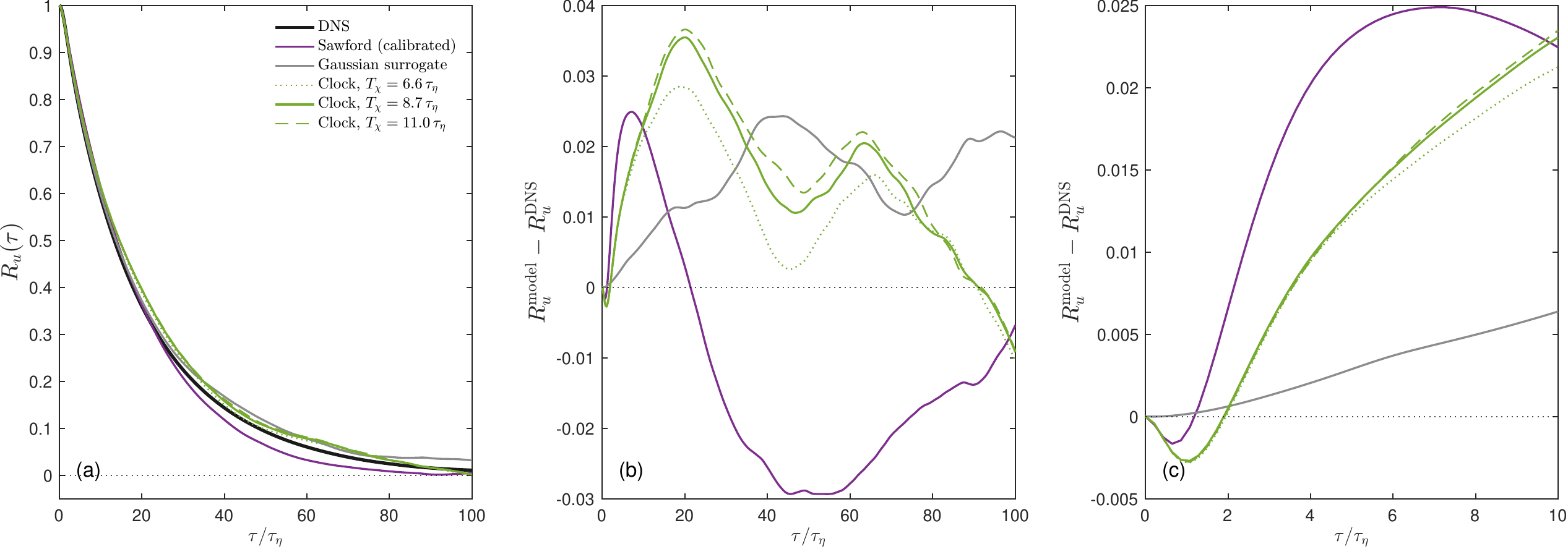}
    \caption{Velocity autocorrelation of the models (from 300 series each)
    against the DNS. (a) $R_u$; (b) deviation from the DNS up to
    $100\,\taueta$, and (c) up to $10\,\taueta$. The Gaussian surrogate equals the
    DNS by construction, so its deviation, $\lesssim0.024$, measures the
    sampling noise of the check; the Sawford deviation is systematic. The
    clock models are introduced in Sec.~\ref{sec:clock}.}
    \label{fig:RuModels}
\end{figure*}

This appendix collects the DNS statistics that calibrate the models and
the details of their construction. The statistics of the local strain
along trajectories, which fix the clock, are shown in Fig.~\ref{fig:chi},
and its independence of the kinetic energy in Fig.~\ref{fig:energy}
(Sec.~\ref{sec:clock}). The velocity autocorrelation of every model is
compared with that of the DNS in Fig.~\ref{fig:RuModels}.

\emph{Shared pipeline.} For every model, three independent velocity
components are generated per particle, $2500$ samples at the DNS interval
$\Delta t$; each value is rounded to four significant digits, as in the DNS
output; $E$ and $P$ follow from Eq.~(\ref{eq:power}); and events are
identified with the conventions of Sec.~\ref{sec:dns}. Each model is run
for $10^5$ particles in ten groups, with a fixed random seed.

\emph{Gaussian surrogate.} The measured $R_u$ is available for lags up to
$1250$ samples ($268\,\taueta$); its noisy tail is tapered to zero by a cosine
over the last $20\%$ of these lags. With $R_k=R_u(k\Delta t)$ and $K=4096$, the
circulant vector
$c=\avg{u^2}[R_0,R_1,\dots,R_K,R_{K-1},\dots,R_1]$ of length $2K$ has the
eigenvalues $\lambda=\mathrm{FFT}(c)$, all non-negative for the measured
$R_u$, so the embedding is exact~\cite{dietrich1997fast}. With
$\boldsymbol\xi$, $\boldsymbol\zeta$ independent standard normal vectors of
length $2K$, the real and imaginary parts of
$\mathrm{FFT}[\sqrt{\lambda/2K}(\boldsymbol\xi+i\boldsymbol\zeta)]$ are two
independent stationary Gaussian series whose covariance is exactly $c$
over their first $K+1$ points; the first $2500$ are kept. This is the
discrete form of Eq.~(\ref{eq:oscillations}).

\emph{Sawford model.} $X=(u,a)$ obeys a linear stochastic differential
equation, Eq.~(\ref{eq:sawford}), with drift matrix $M$ and stationary
covariance $\Sigma=\mathrm{diag}(\avg{u^2},\avg{u^2}/T_Lt_a)$. It is advanced
exactly from one sample to the next, $X_{n+1}=FX_n+\xi_n$, with
$F=e^{M\Delta t}$ and $\xi_n$ Gaussian with covariance $\Sigma-F\Sigma F^{\rm T}$,
starting from the stationary distribution; there is no discretisation
error.

\emph{Clock model.} $\chi$ is advanced exactly per sample as an
autoregressive process, $\chi_k=\mu+\rho(\chi_{k-1}-\mu)+\sigma_\chi(1-\rho^2)^{1/2}\xi_k$
with $\rho=e^{-\Delta t/T_\chi}$, from its stationary distribution; the
internal time $\phi_k$ follows from the rate~(\ref{eq:rate}) by the
trapezoidal rule. The surrogate $\mathbf{G}$ is generated, by circulant
embedding, on an internal grid of half the sampling interval and long
enough for the largest $\phi$ reached, and read out at $\phi_k$ by cubic-spline
interpolation. The strain of the model, $e^{\chi}$, is recorded at the
samples of $P$ for the diagnostics of Fig.~\ref{fig:clockstrain}.

\section{Further tests of the clock model}
\label{app:clocktests}

\begin{figure*}
    \centering
    \includegraphics[width=1.0\linewidth]{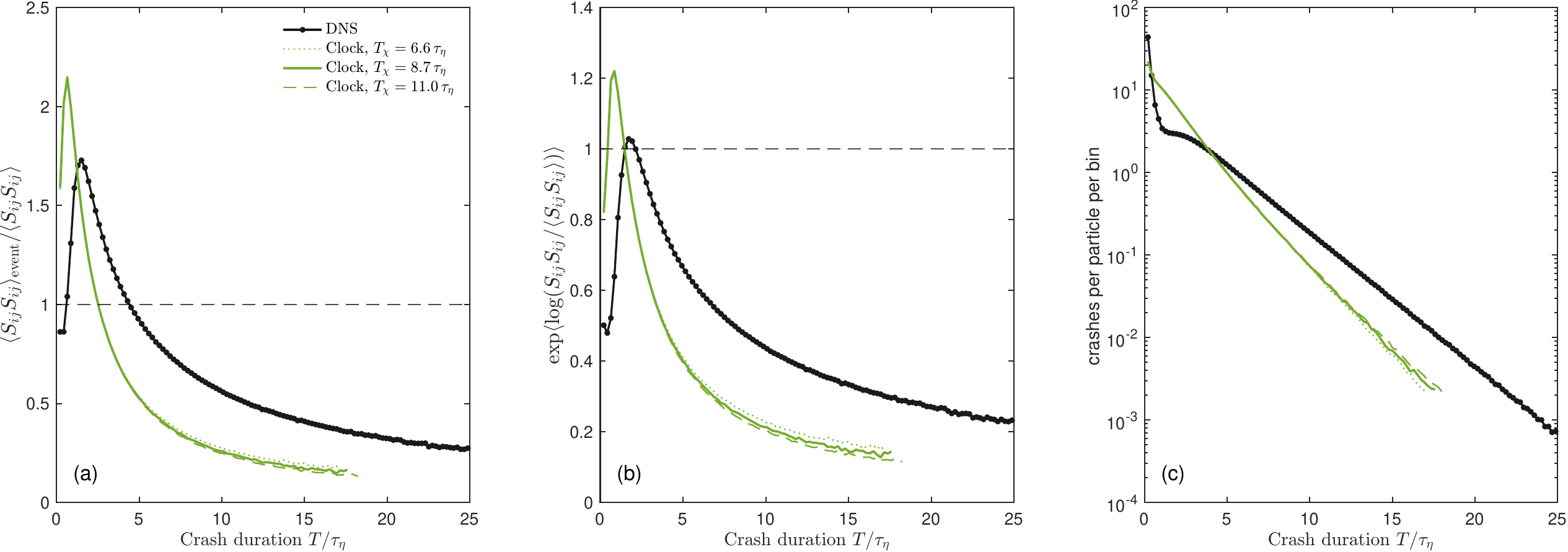}
    \caption{Strain against crash duration in the DNS and in the clock model,
    for $T_\chi=8.70\,\taueta$ (solid) and $6.56$, $11.01\,\taueta$ (thin). (a)
    Event-mean strain relative to its global mean; (b) geometric mean; (c)
    crashes per particle per duration bin.}
    \label{fig:clockstrain}
\end{figure*}

\begin{figure*}
    \centering
    \includegraphics[width=1.0\linewidth]{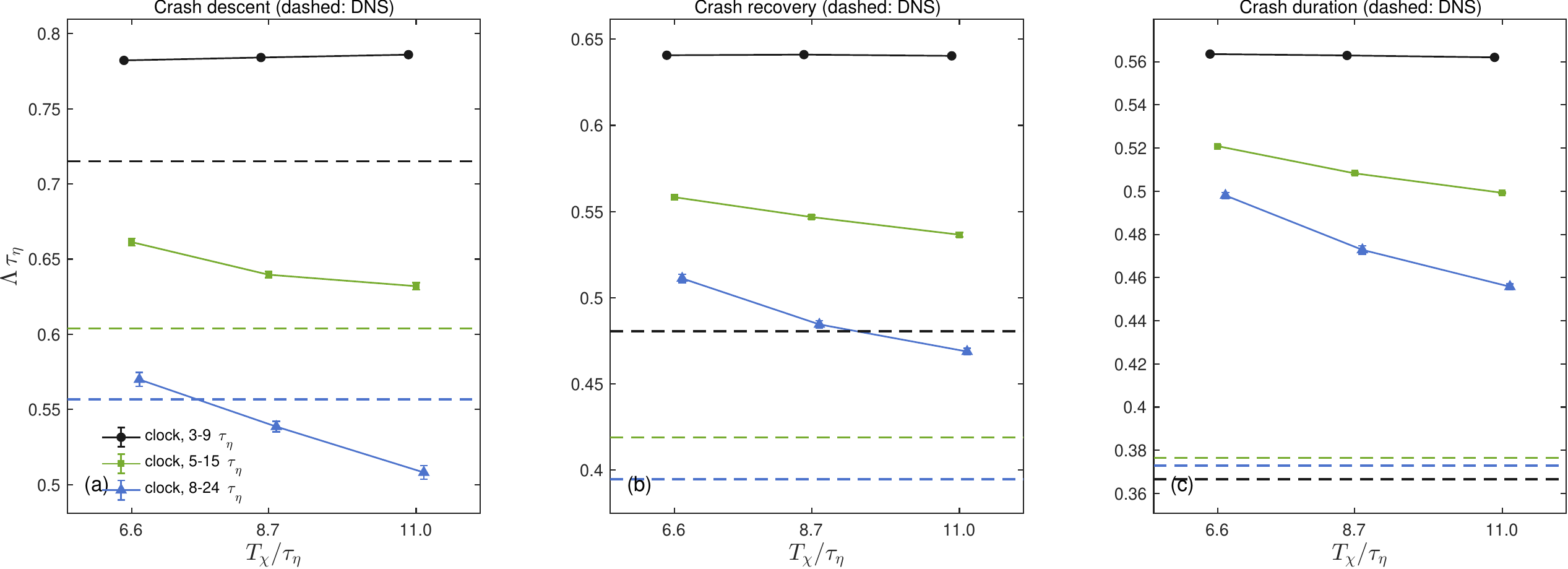}
    \caption{Robustness of the clock model to its correlation time. Crash
    tail rates (mean and standard error over ten groups of particles)
    against $T_\chi$, for the three fit windows; dashed: DNS values in the
    same windows.}
    \label{fig:tchi}
\end{figure*}

\begin{figure*}
    \centering
    \includegraphics[width=1.0\linewidth]{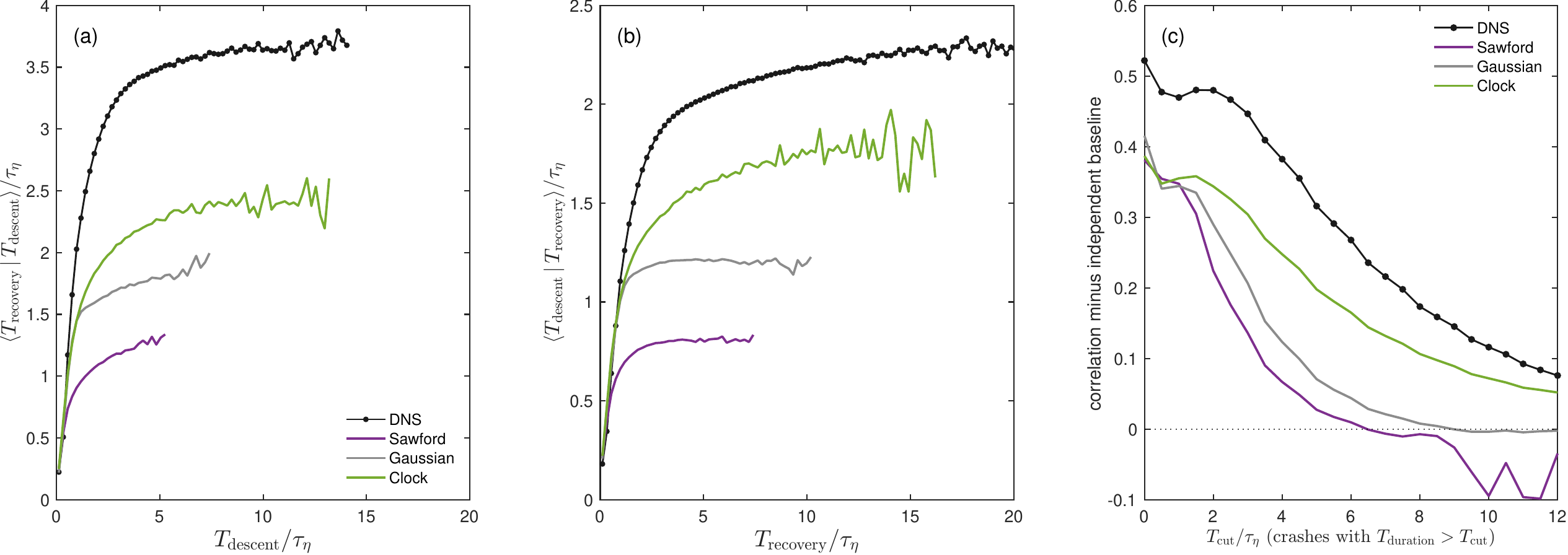}
    \caption{Coupling of descent and recovery in the DNS and in the three
    models. (a) Mean recovery given the descent; (b) mean descent given the
    recovery; (c) correlation of the two phases in excess of that of
    independent phases, for crashes longer than $T_{\rm cut}$.}
    \label{fig:modelcoupling}
\end{figure*}

Three further comparisons accompany the discussion of Sec.~\ref{sec:clock}:
the strain against event duration in the model and in the DNS
(Fig.~\ref{fig:clockstrain}), the sensitivity of the tail rates to the
correlation time of the clock (Fig.~\ref{fig:tchi}), and the coupling of
the two phases of an event in all models (Fig.~\ref{fig:modelcoupling}).

\section{Robustness of the braking diagnostics}
\label{app:braking}

\begin{figure*}
    \centering
    \includegraphics[width=1.0\linewidth]{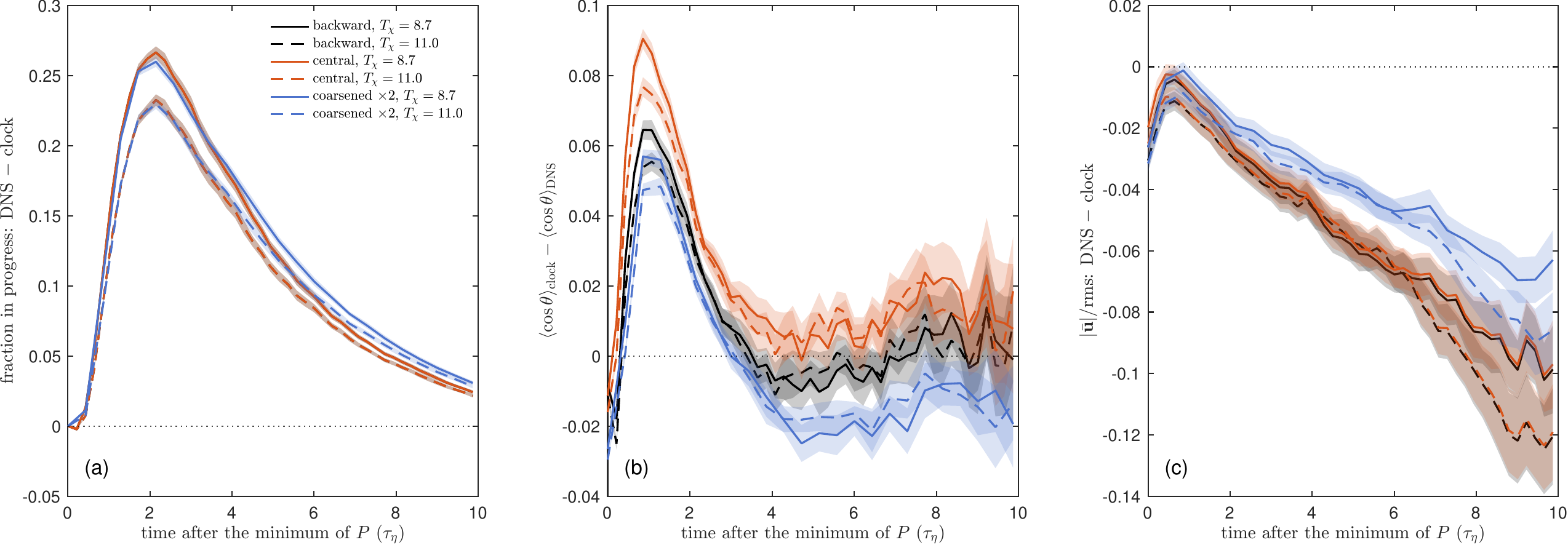}
    \caption{Robustness of the persistent braking. Differences between DNS
    and clock model, for crashes with descents longer than $5\,\taueta$, of
    (a) the fraction of crashes still in progress after the minimum of $P$,
    (b) the alignment, $\avg{\cos\theta}_{\rm clock}-\avg{\cos\theta}_{\rm DNS}$
    (positive: the DNS deceleration is more aligned against the velocity),
    and (c) the speed relative to its root-mean-square value (negative: DNS
    particles slower). Colours: backward differences at the stored sampling,
    central differences, and backward differences on data coarsened by two.
    Solid: clock with $T_\chi=8.7\,\taueta$; dashed: $T_\chi=11.0\,\taueta$. Bands:
    $\pm$ combined standard error over ten groups of particles.}
    \label{fig:brakingrobust}
\end{figure*}

The diagnostics of Sec.~\ref{sec:remains} use an acceleration obtained by
finite differences of the stored velocity. The backward difference makes
the decomposition~(\ref{eq:decomposition}) exact, but the interpretation of
$\bar{\mathbf{a}}$ as the acceleration and of $\theta$ as its alignment should
not depend on this choice. We therefore repeat the analysis, identically
for the DNS and the clock model, with (i) central differences over
$2\Delta t$, $\mathbf{a}_k=(\mathbf{u}_{k+1}-\mathbf{u}_{k-1})/2\Delta t$, with $\bar{\mathbf{u}}$ replaced by $\mathbf{u}_k$,
and (ii) data coarsened by a factor of two, using every second velocity
sample and the power averaged over two samples; we also use the clock
model with its longest plausible memory, $T_\chi=11.0\,\taueta$, the most
favourable case for the model. Figure~\ref{fig:brakingrobust} shows the
differences between DNS and model, with standard errors from ten groups of
particles. In every case the fraction of long crashes still in progress is
larger in the DNS, by 20 to 200 standard errors; the excess alignment is
larger in the DNS during the first two Kolmogorov times after the minimum
of $P$, by 10 to 30 standard errors, and indistinguishable afterwards; and
DNS particles are slower during the recovery, by 5 to 10 standard errors.
The absolute alignment depends somewhat on the differentiation scheme, by
about $0.02$ in $\avg{\cos\theta}$, but the differences between DNS and model
do not.

\pagebreak
\newpage

\bibliography{references}

\end{document}